\documentclass[fleqn,usenatbib]{mnras}

\usepackage{newtxtext,newtxmath}

\usepackage[T1]{fontenc}

\DeclareRobustCommand{\VAN}[3]{#2}
\let\VANthebibliography\thebibliography
\def\thebibliography{\DeclareRobustCommand{\VAN}[3]{##3}\VANthebibliography}

\newcommand{\msun}{\,\rm M_\odot}
\definecolor{ejcol}{rgb}{0,0.5,0.5}
\def\ej#1{\textcolor{ejcol}{{[#1]}}}
\definecolor{ejcol2}{rgb}{0,0.8,0.1}

\defcitealias{Shin+2025}{Paper~I}
\defcitealias{Shin+2026}{Paper~II}

\usepackage{graphicx}	
\usepackage{amsmath}	
\usepackage{pifont}
\usepackage{hyperref}
\usepackage{comment}

\title[AGN jet feedback in dwarf galaxies]{The MandelZoom project III: intermediate-mass black hole growth regulated by stellar feedback and AGN jets from accretion disc to circumgalactic scales}
\author[E. -J. Shin et al.]{
Eun-jin Shin,$^{1,2,5}$\thanks{eunjin.shin@astro.su.se}
Debora Sijacki,$^{1,2}$
Martin A. Bourne,$^{2,3}$
Matthew C. Smith,$^{4}$
Rosie Y. Talbot$^{4}$ and
\newauthor
Sophie Koudmani$^{2,3}$
\\
$^{1}$Institute of Astronomy, University of Cambridge, Madingley Road, Cambridge CB3 0HA, UK\\
$^{2}$Kavli Institute for Cosmology, Cambridge, University of Cambridge, Madingley Road, Cambridge CB3 0HA, UK\\
$^{3}$Centre for Astrophysics Research, Department of Physics, Astronomy and Mathematics, University of Hertfordshire, College Lane, Hatfield, AL10 9AB, UK\\
$^{4}$Max-Planck-Institut f\"ur Astrophysik, Karl-Schwarzschild-Str. 1, D-85748, Garching, Germany\\
$^5$Department of Astronomy, Stockholm University, AlbaNova University Centre, SE-106 91 Stockholm, Sweden
}

\date{MNRAS, submitted}

\pubyear{\the\year{}}

\begin{document}
\label{firstpage}
\pagerange{\pageref{firstpage}--\pageref{lastpage}}
\maketitle

\begin{abstract}
Mounting observational evidence suggests that AGN feedback may be an important, yet theoretically largely overlooked, process in dwarf galaxies.
To explore this emerging scenario, we present multi-scale hydrodynamical simulations of Blandford--Znajek jet feedback in an isolated dwarf galaxy hosting an intermediate-mass black hole (IMBH) and a nuclear star cluster (NSC). Our simulations resolve gas inflow from galactic scales to the self-gravity radius of the IMBH accretion disc ($\lesssim 0.01$~pc) and self-consistently follow black hole (BH) accretion, spin evolution and jet feedback within the multiphase interstellar medium (ISM). The NSC promotes the formation of a cold circumnuclear disc, which keeps feeding the IMBH despite the sustained jet activity over 100~Myr. The jets carve low-density channels above the disc and inflate hot bipolar cavities that drive bow and lateral shocks, heating and pressurising the central few hundred parsecs. On larger scales, the jets transport energy into the circumgalactic medium (CGM), where jet-driven shock heating greatly exceeds that within the disc, driving warm-ionised and hot outflows with typical radial velocities of $10^3$--$10^4~{\rm km\,s^{-1}}$. Although star formation within the central kiloparsec is only weakly suppressed, jet feedback significantly alters the thermal state and kinematics of the ISM. The predicted nuclear radio emission places our jetted dwarf galaxy on the fundamental plane of BH activity. Our simulations provide predictions for jet radio emission, multiphase outflows and resolved ISM kinematics and turbulence that future observations with the SKA, the ELT and NewAthena may be able to test.

\end{abstract}

\begin{keywords}
accretion, accretion discs -- black hole physics -- methods: numerical -- galaxy: dwarf -- galaxies: star formation
\end{keywords}



\section{Introduction}

Understanding the growth of central supermassive black holes (BHs) and the impact of active galactic nucleus (AGN)-driven feedback on their host galaxies and surrounding large-scale environments is fundamental to understanding galaxy formation and evolution. Accretion onto massive BHs can release copious amounts of energy, shaping the gas content, its thermodynamics, as well as star formation histories of their host galaxies \citep{Fabian2012, Harrison2017}. Understanding how this process operates is challenging due to its inherent multi-scale nature, spanning a vast range of spatial scales, from the BH event horizon and its immediate surroundings to the host galaxy and, ultimately, the intergalactic medium \citep[IGM;][]{Cui+Lin2025, Oei+2024}. Specifically, AGN  jets provide a direct link across these scales, transporting energy and momentum from the nuclear region into the interstellar and circumgalactic media (ISM and CGM) on kiloparsec scales and beyond \citep{Blandford+2019, Mukherjee+2025review}. 

While much of the literature has focused on radio jets in high-mass groups and clusters \citep{Bourne+Yang2023review}, low-mass galaxies provide a particularly sensitive regime in which this coupling can be investigated. 
Their shallow gravitational potentials may make their ISM and CGM susceptible to a comparatively modest amount of AGN feedback, allowing BH activity to alter gas retention, cooling, and star formation \citep[e.g.,][]{Silk2017, Dashyan+2018, Koudmani+2022, Ortame+2026}. At the same time, BHs in dwarf galaxies may retain information about BH seed formation and early growth, which \textit{JWST} has now started to probe, extending constraints on BH–galaxy co-evolution into the very important but poorly understood low-mass regime \citep{Volonteri2010, Greene2012, Greene+2020, Mezcua2021}. 

Observational evidence for BH activity in this regime has expanded substantially over the past decade. Spatially resolved emission-line diagnostics have revealed AGN-like ionisation \citep[e.g.][]{Mezcua+DominguezSanchz2020,
Mezcua+DominguezSanchez2024}, while large spectroscopic surveys have substantially increased the census of AGN candidates in low-mass galaxies \citep[e.g.][]{Pucha_2026}.  Radio surveys have identified compact sources consistent with accreting massive BHs \citep[e.g.][]{Reines+2020,Yang_2022}, as well as radio emission exceeding that expected from star formation \citep[e.g.][]{Mezcua+2019,Davis+2022, Eberhard+2024}. Moreover, recent observations have revealed evidence for radio jets and ionised gas outflows in dwarf galaxies, suggesting that accreting BHs can drive mechanical feedback even in low-mass systems \citep[e.g.][]{Flores+2025,morales2026, Romano+2026}. Multi-wavelength spectral-energy-distribution modelling and optical variability studies also suggests a potentially substantial population of AGN \citep{Bichanga+2024, Kaviraj+2026}, while X-ray surveys provide complementary constraints on AGN incidence \citep{Mezcua+2018, Birchall+2020, Igo+2026}, although the inferred incidence depends sensitively on sample selection and on the decomposition of stellar and AGN emission. \textit{JWST} and \textit{Euclid} are now extending these searches towards fainter galaxies and higher redshifts, including obscured and dual-AGN candidates that are difficult to identify with conventional optical diagnostics \citep[e.g.][]{Iani+2026, Mezcua+2026}. Together, these multi-wavelength searches increasingly reveal accreting BHs in low-mass galaxies, while leaving their true incidence poorly constrained.

Beyond establishing the presence of accreting BHs, a growing set of observations indicate that their activity can affect the host gas. Radio observations of AGN in dwarf galaxies suggest that they can launch jets with kinetic powers comparable to those of more massive radio galaxies \citep{Mezcua+2019, Flores+2025}, while integral-field spectroscopy has revealed spatially extended ionised outflows whose kinematics or energetics cannot always be explained by stellar processes alone \citep{Liu+2020, RodriguezMorales+2025, Aravindan+2025}. The dwarf starburst galaxy Henize 2-10 illustrates that these interactions need not exclusively suppress star formation: a $\sim150$~pc ionised filament connects the vicinity of its central accreting BH to a region of recent star formation, with gas kinematics consistent with a bipolar outflow that may have triggered the formation of young stars \citep{Reines+2011, Schutte+Reines2022}. Together, these observations demonstrate that AGN can perturb gas beyond the nuclear region in at least some dwarf galaxies. Whether such interactions are sufficiently frequent, energetic, and sustained to regulate the gas reservoirs and long-term star-formation histories of the broader dwarf-galaxy population, however, remains uncertain.

The growing evidence for active BHs in dwarfs presents a related theoretical challenge: how can BHs acquire and sustain a supply of gas in the shallow potentials of low-mass galaxies? Stellar feedback can repeatedly heat, disrupt, or expel dense nuclear gas, making BH fuelling highly variable and intermittent. The dynamical retention of BHs may pose an additional difficulty. Cosmological simulations suggest that BHs can remain off-centre for extended periods in the low-density central regions of dwarf galaxies, although this result is sensitive to numerical resolution and the treatment of unresolved dynamical friction \citep[e.g.][]{Bellovary+2021, Ma+2021, Genina+2024}. Sustained BH growth in low-mass galaxies therefore depends critically on the ability of their nuclear environments both to accumulate dense gas and to ensure that the BH remains co-located in dense, nuclear regions for extended periods of time. 

Nuclear star clusters (NSCs) may alleviate both the dynamical and fuelling aspects of this problem. These compact stellar systems are common in low-mass galaxies \citep{Sanchez-Janssen+2019, Neumayer+2020, Hoyer+2021, Poulain+2025}, and their high stellar densities provide favourable conditions for both the formation of massive BH seeds and their subsequent growth into intermediate-mass BHs (IMBHs). Runaway stellar collisions and hierarchical BH mergers can build up BH mass, while tidal disruption events may provide an additional, episodic source of fuel \citep[e.g.][]{Katz+2015, Fujii+2024, Rantala+2024, Rantala+2025}. By deepening the nuclear potential, an NSC may also help retain the BH near the galactic centre. Recent simulations further suggest that the presence of an NSC can promote (low angular momentum) gas accumulation in the nuclear region and hence enhance BH growth \citep{Partmann+2025, Shin+2025, Shin+2026}.

Beyond the dwarf-galaxy context, a complementary set of studies has focused more specifically on how BHs are fuelled on small scales, with AGN jets followed self-consistently towards much larger spatial scales. Notable examples include multizone frameworks that follow bidirectional inflow and outflow from the BH horizon to the Bondi radius \citep{Cho+2026, Guo+2025}, cosmological zoom-in simulations resolving the formation and magnetised structure of AGN accretion discs \citep{Hopkins+2024a, Hopkins+2024b}, followed by general relativistic magnetohydrodynamic (GRMHD) simulations connecting these cosmologically formed discs to relativistic jet launching  \citep{Kaaz+2025}, simulations of super-Eddington-fed jets \citep{Regan+2019}, and relativistic-hydrodynamic models linking flickering jet activity to time-variable fuelling \citep{Whitehead+2023}. It is worth noting that the assumed accretion disc geometry itself also shapes the predicted spin vector evolution, and hence likely both the jet feedback strength and direction: the thin disc treatments assume efficient Bardeen-Petterson alignment \citep[see e.g.][]{Dubois+2014, Fiacconi+2018}, whereas the geometrically thick disc models generally predict less efficient alignment, where Lense-Thirring precession has a greater role \citep[][]{Koudmani+2024, Husko+2026}. 

Accurately tracing the transport of gas from galactic scales down to the accretion disc, while capturing the dynamical evolution of the entire system, requires sub-parsec resolution in the nuclear region, together with a self-consistently evolved model of the accretion disc and BH.  \citet{Fiacconi+2018} developed a subgrid model that evolves a thin $\alpha$-disc together with the mass and spin of its BH, using the mass and angular momentum supplied by the resolved galactic environment and accounting for Bardeen–Petterson torques. In \citet{Shin+2025, Shin+2026}, we applied this framework to simulations of a low-mass galaxy containing an NSC, thereby connecting resolved galactic inflows and the formation of a circumnuclear disc (CND) to the accretion disc. These simulations showed that the CND is not a steady gas reservoir. In-situ star formation and feedback from newly formed stars heat and disturb the nuclear gas and can partially disrupt the CND, producing an irregular and intermittent supply of gas to the BH–accretion disc system. These works therefore showed how the evolving stellar and gaseous structure of the nucleus regulates BH accretion and spin evolution.

The next step is to determine how the feedback powered by BH accretion responds to, and subsequently modifies, the same evolving nuclear environment. Building on the model of \citet{Fiacconi+2018}, \citet{Talbot+2021} coupled the evolving BH–accretion disc system to the high-resolution jet feedback model of \citet{Bourne+Sijacki2017} via the Blandford–Znajek process, allowing the jet power and direction to respond self-consistently to BH fuelling and spin evolution. Applications to Seyfert-like nuclei showed that interactions between a spin-driven jet and a dense CND can generate variable jet activity, disrupt the inner disc, entrain cold gas, and drive large-scale multiphase outflows \citep{Talbot+2021, Talbot+2022}. In these calculations, however, the nuclear gas distribution was initialised with a prescribed CND rather than with a CND that formed and was continually restructured by galactic inflow, in-situ star formation, and stellar feedback. A self-consistent feedback cycle therefore requires combining the evolving NSC–CND environment \citep{Shin+2025, Shin+2026}, and crucially adopting a resolved ISM model \citep{Smith+2021}, with an accretion- and spin-dependent Blandford–Znajek jet, which we update using the latest GRMHD simulations. 

This framework allows us to study how stellar feedback regulates BH fuelling within a clumpy, multiphase nuclear environment and how the resulting jet propagates through and affects the CND, ISM, and CGM. We quantify the resulting changes in gas structure, temperature, pressure, star formation, and BH growth. Our aim is to determine how jet feedback in low-mass galaxies emerges from the time-dependent coupling between small-scale accretion physics and the large-scale galactic environment.

The remainder of this paper is organised as follows. In Section~\ref{sec:methods}, we describe the initial conditions and the modelling of ISM thermodynamics, star formation, and stellar feedback (Section~\ref{sec:IC+ISM}), the refinement schemes (Section~\ref{sec:method-refinement}), and the coupled BH accretion, spin evolution, and Blandford--Znajek jet feedback model (Section~\ref{sec:BZ-model}).
In Section~\ref{sec:results}, we first provide an overview of the simulations (Section~\ref{sec:overview}), followed by an analysis of jet propagation through the galactic disc and the evolution of the CND (Section~\ref{sec:evolution}), and the coupled evolution of jet- and SN-driven outflows (Section~\ref{sec:slice}). We then examine how jet-induced compression, heating, and backflows modify the star formation history (Section~\ref{sec:sfr}). We compare the energy budgets of stellar and AGN jet feedback and quantify shock-induced compression and irreversible energy dissipation (Section~\ref{sec:energy}), before examining the impact of jet feedback on the ISM and CGM (Sections~\ref{sec:prof} and~\ref{sec:mollweide}, respectively).
In Section~\ref{sec:discussion}, we discuss the interplay between stellar and AGN jet feedback, the observational implications of our findings, and the limitations of our modelling. We summarise our main findings in Section~\ref{sec:conclusion}.

\section{Numerical methods}
\label{sec:results}

\subsection{Numerical code, initial conditions and ISM physics modelling}
\label{sec:IC+ISM}
We perform numerical simulations using the moving-mesh code {\sc Arepo} \citep{Springel+2010, Pakmor+2016}, which solves gravity with a hierarchical tree particle-mesh method and hydrodynamics with a second-order finite-volume Godunov scheme on an unstructured Voronoi mesh. We adopt a quasi-Lagrangian refinement strategy which maintains gas cell masses close to the target value of $20 \msun$ across most of the domain, except in regions where additional refinement is applied: super-Lagrangian refinement within the central 10~pc around the BH and a refinement scheme associated with the jet (see Section~\ref{sec:method-refinement} for details). 

We largely adopt the initial conditions, baryonic physics, and resolution scheme from \citetalias{Shin+2025}, and briefly summarise the setup and any modifications here. We initialise an isolated dwarf galaxy with a total mass of $10^{10}~\msun$ following a WLM-like system \citep{Smith+2021}, generated using {\sc MakeNewDisk} \citep{Springel+2005}. The initial galaxy model consists of a \citet{Hernquist1990} dark matter halo ($c=15$, $\lambda=0.035$, $R_{\rm vir}=41$~kpc) and stellar and gaseous discs with masses of $9.75\times10^6~\msun$ and $6.83\times10^7~\msun$, respectively. Both discs follow exponential radial profiles with a scale length of $1.1$~kpc. The stellar disc has a Gaussian vertical profile with a scale height of $0.7$~kpc, while the gas disc is initialised at $10^4$~K in vertical hydrostatic equilibrium. We adopt fixed particle masses of $20~\msun$ and $1640~\msun$ for stars and dark matter, respectively, and gravitational softening lengths of $1.75$~pc for gas and stars, and $20$~pc for dark matter. To avoid artificial starbursts at the beginning of the simulation as the initial conditions settle, we first relax the system for $100$~Myr with cooling and turbulence driving enabled but star formation disabled.

Our setup also explicitly includes a CGM. Within the virial radius of 41~kpc, we initialise the CGM with the same Hernquist density profile as the dark matter halo and a corresponding temperature profile to establish hydrostatic equilibrium in the dark matter potential \citep{Shin+2021}. Although hydrostatic equilibrium is an idealisation of our initial conditions, the adopted density and temperature profiles are in good agreement with those of dwarf galaxies at $z=0$ in cosmological zoom-in simulations \citep[][for details, see Appendix~A in \citetalias{Shin+2025}]{Koudmani+2022}. The total CGM mass is $2.64\times10^7\msun$. The system is embedded in a uniform background medium with a hydrogen number density of $n_{\rm H}=2.24\times10^{-6}\,{\rm cm}^{-3}$ and a temperature of $3000$~K, within a computational box of dimensions $200\times200\times4000~{\rm kpc}^3$. We additionally insert an NSC at the minimum of the gravitational potential, hosting an IMBH. Motivated by observations \citep{Georgiev+2016}, the NSC has a mass of $3.16\times10^6 \msun$ and an effective radius of $5$~pc, and is modelled with a Hernquist profile using $5\times10^5$ equal-mass collisionless stellar particles with gravitational softening $0.175$~pc.
Radiative heating and cooling are modelled using the {\sc Grackle} chemistry and cooling library \citep{Smith+2017}, which follows the non-equilibrium abundances of six primordial species and includes metal-line cooling from {\sc Cloudy} tables \citep{Ferland+2013}. We adopt the metagalactic UV background from \citet{Haardt+Madau2012}, with self-shielding corrections following \citet{Rahmati+2013}.

Early stellar feedback from massive stars is included following \citet{Smith+2021}, accounting for photoionisation and photoelectric heating from far-UV and ionising radiation. Ionised regions are modelled using a directionally resolved Str\"omgren-type approximation, and gas within $\ion{H}{II}$ regions is heated to $10^4$~K. The interstellar radiation field additionally contributes to photoelectric heating through a metallicity-dependent dust-to-gas scaling relation. Core-collapse supernova (SN) feedback from massive stars is included following \citet{Smith+2021}, injecting mass, metals, energy, and momentum into neighbouring gas cells using a mechanical feedback scheme that captures unresolved momentum during the Sedov–Taylor phase. Each SN releases $10^{51}$~erg of energy. 

\subsection{Refinement around the BH}
\label{sec:method-refinement}
As in \citetalias{Shin+2025}, we adopt the super-Lagrangian refinement scheme of \citet{Curtis+Sijacki2015} to resolve gas inflow down to the self-gravity radius of the accretion disc around the BH. A spherical refinement region of radius $R_{\rm ref}=10$~pc is centred on the BH. Within this region, the maximum allowed cell radius is initially imposed to increase linearly from $0.01$~pc at the BH position to $1$~pc at the outer boundary.  Gas cells are adaptively split or merged to satisfy our super-Lagrangian refinement condition, such that a minimum effective cell radius of $2.5\times10^{-3}$~pc is achieved at the BH position. 

To further ensure that the self-gravitating region of the accretion disc is well resolved, we apply an additional mass-based refinement criterion around the instantaneous self-gravity radius $r_{\rm SG}$. The target cell volume is set to $V_{\rm SG}=4\pi r_{\rm SG}^{3}/(3N_{\rm SG})$, with $N_{\rm SG}=125$, and the corresponding target cell mass is $m_{\rm SG}=\rho V_{\rm SG}$. This is equivalent to a target effective cell radius of $r_{\rm SG}/5$. The self-gravity refinement is applied at full strength within $r_{\rm SG}$, with a buffer of width $r_{\rm SG}$ over which the refinement criterion is smoothly relaxed using a half-cosine taper, reaching zero at $r=2r_{\rm SG}$. This ensures that the self-gravity radius of the accretion disc is well resolved while avoiding an abrupt transition in resolution. To prevent the formation of artificially low-mass star particles in this high-resolution region, star formation is turned off in refined gas cells with masses below $0.08 \msun$\footnote{The treatment of star formation in the highly refined central region has been extensively examined in our previous studies. In \citetalias{Shin+2025}, we confirmed that gas cells below the adopted mass threshold would not have satisfied the Jeans instability criterion even without this additional restriction. Furthermore, in \citetalias{Shin+2026}, we explored alternative star formation prescriptions, including a fixed Jeans threshold based on the target gas cell mass and an increased star formation efficiency. Although these modifications affect the spatial distribution and efficiency of nuclear star formation, the overall star formation rates (SFRs) and BH growth remain largely robust to these choices.}.

Following \citet{Bourne+Sijacki2021}, we apply a mass-based refinement criterion within the BH refinement region to resolve the jet injection region and its immediate surroundings. At a distance $r$ from the BH, the maximum allowed cell mass is given by $m_{\rm max}^{\rm (jet)}(r)=M_{\rm jet}\left[(\alpha-\beta)(r/R_{\rm jet})^\kappa+\beta\right]$ for $r\leq\min(R_{\rm ref},\gamma R_{\rm jet})$, where $\kappa=\ln[(1-\beta)/(\alpha-\beta)]/\ln\gamma$. In the absence of truncation by $R_{\rm ref}$, this profile increases from $\beta M_{\rm jet}$ at the BH position to $\alpha M_{\rm jet}$ at $R_{\rm jet}$ and reaches $M_{\rm jet}$ at $\gamma R_{\rm jet}$. Here, $M_{\rm jet}=2 \msun$ is the target gas mass enclosed within the jet injection region, $R_{\rm jet} < 20$~pc is its radius, and we adopt $(\alpha,\beta,\gamma)=(0.1,0.01,2)$.

To avoid excessive refinement of the dense CND, the jet-based mass-refinement criterion is progressively relaxed with increasing density using a hyperbolic-tangent transition centred at $n_{\rm H}=4.1\times10^{3}\,\mathrm{cm}^{-3}$ which spans two orders of magnitude in $n_{\rm H}$. Furthermore, to maintain enhanced resolution as the jet propagates away from the injection region, jet material is tracked using a passive scalar, with $f_{\rm jet}$ denoting the local mass fraction of jet material. Cells containing jet material are subject to a volume-refinement criterion with target volume $V_{\rm target}=wV_{\rm min}[1-\log_{10}(f_{\rm jet})]+(1-w)M_{\rm gas, target}/\rho$, where $V_{\rm min}=(50$~pc)$^3$, $M_{\rm gas, target}=20 \msun$ is the target gas-cell mass and $w={1+\exp[-4(5+\log_{10}f_{\rm jet})]}^{-1}$. Thus, jet-dominated cells are refined toward the prescribed minimum jet-cell volume, while cells in which the jet tracer has been diluted transition smoothly back to the standard quasi-Lagrangian resolution. Under the jet-volume criterion, cells are eligible for refinement when their volume exceeds both $V_{\rm target}$ and the minimum permitted cell volume. Derefinement is prohibited under the same conditions and otherwise remains subject to the standard derefinement criteria.

 \begin{figure*} \includegraphics[width=\textwidth]{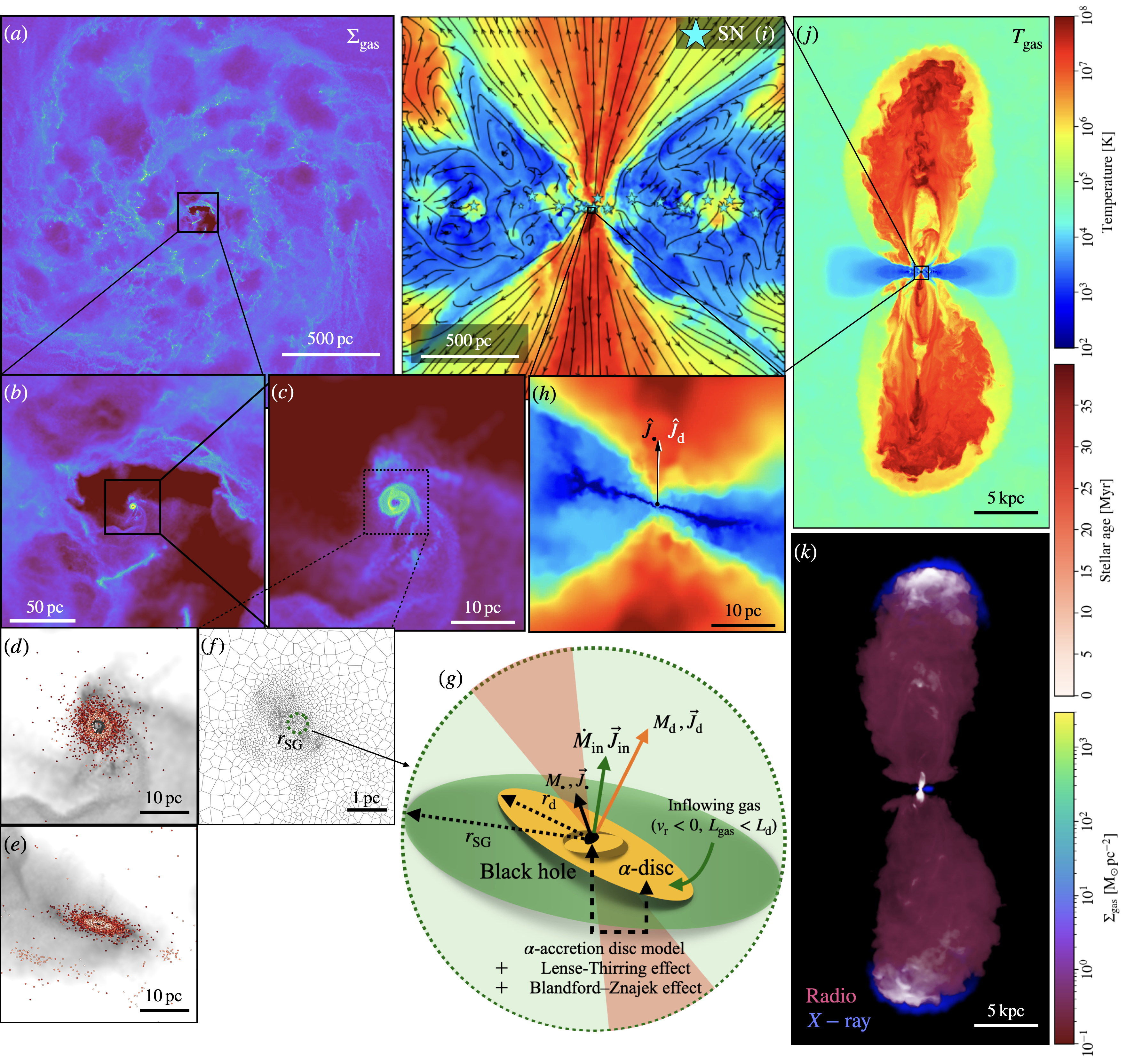}
 \caption{
    Overview of our simulated galaxy subject to AGN-driven jet feedback. Panels {\it (a) -- (c)} show gas surface density from galactic disc to CND scales at $t=400$~Myr.
    Panels {\it (d)} and {\it (e)} show the same spatial scale as panel {\it (c)}, but present face-on and edge-on views of the CND, respectively, with star particles overlaid on the gas distribution. Panel {\it (f)} shows the Voronoi mesh illustrating the super-Lagrangian/jet refinement scheme, in which gas-cell sizes decrease toward the BH, reaching a spatial resolution of $<0.01$~pc. Panel {\it (g)}  schematically summarises the adopted $\alpha$-disc model, including Lense--Thirring alignment, accretion disc, and BH spin, as well as jet launching through the Blandford--Znajek mechanism. Panels {\it (h) -- (j)} show temperature slices on progressively larger spatial scales, illustrating cold CND gas, multiphase ISM shaped by SN explosions and hot jet material. The arrow versors in panel {\it (h)} denote the relative orientations of the BH spin, $\hat{J}_{\bullet}$, and the disc angular momentum, $\hat{J}_{\rm d}$. Panel {\it (i)} additionally shows the gas velocity field and newly formed stars, with individual SN events marked with a blue star symbol. Panel {\it (j)} highlights the large-scale jet structure, including turbulent lobes, cocoons and bow shocks. Panel {\it (k)} presents a synthetic X-ray/radio composite image, with blue tracing the high-energy X-ray band and pink tracing the synchrotron emissivity as a proxy for radio emission. See Section~\ref{sec:overview} for details.}
    \label{fig:main}
\end{figure*}

\subsection{BH accretion and Blandford--Znajek-jet feedback model}
\label{sec:BZ-model}
BH accretion is modelled following \citetalias{Shin+2025}, based on the $\alpha$-disc framework of \cite{Fiacconi+2018}. In addition, we implement Blandford--Znajek jet feedback following \citet{Talbot+2021}. The main components of the model therefore follow these previous works, while here we describe the modifications introduced relative to the earlier implementation.

In our approach, the mass and angular momentum supplied by the surrounding ISM to the subgrid accretion disc are measured directly from gas within the $\alpha$-disc self-gravity radius, $r_{\rm SG}$. We consider gas cells located within a spherical region of radius $r_{\rm SG}$ around the BH\footnote{In \citetalias{Shin+2025}, the inflow rate was estimated across a spherical shell spanning $0.5,r_{\rm SG}<r<1.5,r_{\rm SG}$. In the present work, we instead measure the inflow using gas within $r_{\rm SG}$ and apply a cubic-spline kernel weighting, allowing the gas properties in the immediate vicinity of the BH to be weighted more strongly.}. We retain only cells with inward radial velocity and specific angular momentum $L_{\rm gas}<L_{\rm d}$, where $L_{\rm d}$ is the mean specific angular momentum of the subgrid accretion disc (see Appendix~A in \citet{Fiacconi+2018}). The latter criterion selects gas with sufficiently low angular momentum that can circularise onto the $\alpha$-disc.

The inflow rate is estimated from the kernel-weighted radial mass and angular momentum flux as
\begin{equation} 
\dot{M}_{\rm in}=-4\pi\bar{r}_{\rm cell}^{2}\frac{\sum_j\rho_j u_{{\rm r},j}W(d_j)}{\sum_jW(d_j)}\,. 
\end{equation}
\begin{equation} 
\vec{L}_{\rm in}=\frac{\dot{\vec{J}}_{\rm in}}{\dot{M}_{\rm in}}=\frac{\sum_j\rho_j u_{{\rm r},j}\vec{L}_jW(d_j)}{\sum_j\rho_j u_{{\rm r},j}W(d_j)} \,. 
\end{equation}
Here, $\rho_j$ and $u_{{\rm r},j}$ are the density and radial velocity of cell $j$, respectively, $\vec{L}_j=(\vec{r}_j-\vec{r}_{\bullet})\times(\vec{v}_j-\vec{v}_{\bullet})$ is its specific angular momentum relative to the BH, and $W(d_j)$ is the cubic-spline kernel evaluated at $d_j=|\vec{r}_j-\vec{r}_{\bullet}|/r_{\rm SG}$. The sums extend over the selected inflowing cells that can circularise onto the accretion disc. The kernel-weighted mean effective cell radius is defined as
\begin{equation} 
\bar{r}_{\rm cell}=\frac{\sum_jr_{{\rm cell},j}W(d_j)}{\sum_jW(d_j)} \,. 
\end{equation}
The relevant scale is the outer boundary of the subgrid accretion disc, $r_{\rm d}$, to which the inflowing gas is delivered. We have verified that the relation $\bar{r}_{\rm cell}\simeq r_{\rm d}$ is maintained throughout the simulations. 
This prescription therefore provides an approximate measure of the mass and angular momentum inflow delivered to the unresolved accretion disc at $r_{\rm d}$.
These quantities are then used to update the mass and angular momentum of the $\alpha$-disc, which in turn determines the evolution of the coupled BH-accretion disc system following the solution of \citet{Shakura+Sunyaev1973}, including the effects of Bardeen-Petterson alignment and Blandford-Znajek jet feedback implemented following \citet{Talbot+2021}. 

Specifically, the jet power can be expressed as
\begin{equation} \label{eq:e_BZ}
\dot{E}_{\rm BZ}=\epsilon_{\rm BZ}\dot{M}_{\rm BH,0}c^2 \,, 
\end{equation}
where $\dot{M}_{\rm BH,0}$ is the rest-mass accretion rate supplied to the BH horizon. In our implementation, it is related to the mass-depletion rate of the subgrid accretion disc, $\dot{M}_{\rm d}$, through
\begin{equation} 
\dot{M}_{\rm BH,0}=\frac{\dot{M}_{\rm d}}{1+\eta_{\rm jet}} \,, 
\end{equation}
where $\eta_{\rm jet}=\dot{M}_{\rm J}/\dot{M}_{\rm BH,0}=1$ is the jet mass-loading factor. 

The Blandford-Znajek efficiency is given by
\begin{equation} 
\epsilon_{\rm BZ}=\frac{\kappa}{4\pi}\phi_{\rm BH}^{2}f(a_\bullet) \,, \end{equation}
where $\kappa=1/(6\pi)$ corresponds to a split-monopole magnetic field geometry, $\phi_{\rm BH}$ is the dimensionless magnetic flux threading the BH horizon, and $f(a_\bullet)$ describes the higher-order dependence of the jet efficiency on the BH spin. We adopt the definitions of $f(a_\bullet)$ and the dimensionless horizon angular frequency $\omega_{\rm H}$ from \citet{Tchekhovskoy+2011}, as implemented by \citet{Talbot+2021}. Our modification concerns the magnetic-flux prescription. Instead of the thick-disc calibration, we use the more recent spin-dependent fit inferred from the thin-disc ($H/R=0.1$) GRMHD simulations of \cite{{Lowell+2025}} (see Appendix~\ref{appendix:BZ-eff}).

The jet is launched along the BH spin axis, and its direction subsequently follows the evolving BH spin.
Jet mass, momentum, and energy are deposited into gas cells within a bipolar conical region extending from $r=0$ to $r_{\rm jet}$, with an opening angle of $\theta_{\rm jet}=30^\circ$. The injection radius is adaptively varied between 1~pc and 20~pc so that the enclosed gas mass remains $M_{\rm jet}=2 \msun$. We additionally require at least ten gas cells in each cone of the injection region. The jet is injected assuming kinetic energy conservation \cite[see][for a detailed discussion]{Bourne+Sijacki2017}. We adopt a top-hat injection profile, such that the amount deposited into each cell is proportional to its volume, corresponding to a uniform injection rate per unit volume. The weights are normalised independently in the two cones, ensuring that each receives one half of the total injected mass and momentum. The injected velocity is directed parallel or antiparallel to the instantaneous BH spin axis, rather than radially away from the BH, thereby producing a collimated bipolar outflow. The jet axis subsequently follows the evolving BH spin direction.
We initialise the BH with a mass of $10^4 \msun$, a subgrid accretion-disc mass of $100 \msun$, a dimensionless spin parameter of $0.25$, and an initial Eddington ratio of $10^{-3}$. The initial accretion-disc mass is chosen such that the gas inflow rate onto the accretion disc and the BH accretion rate are approximately balanced (see Appendix~\ref{appendix:BH}), while the initial BH spin is motivated by the equilibrium spin of $\sim0.29$ found in GRMHD simulations with $H/R=0.1$ by \citet{Lowell+2025}. The angular-momentum vectors of the BH and the subgrid accretion disc are initially aligned with each other and oriented perpendicular to the galactic disc. In the presence of an NSC, the CND forms within the first 5 Myr of the simulation. The jet is launched at 10 Myr, which we define as $t=0$ Myr for the subsequent evolution. We perform paired simulations with and without an AGN jet. Both use identical initial conditions and the same BH evolution prescriptions, including the mass removed to supply the jet and the Blandford–Znajek spin-down torque. The sole difference is that jet mass, momentum, and energy are deposited into the surrounding gas only in the simulations with an AGN jet.

 \begin{figure*} \includegraphics[width=\textwidth]{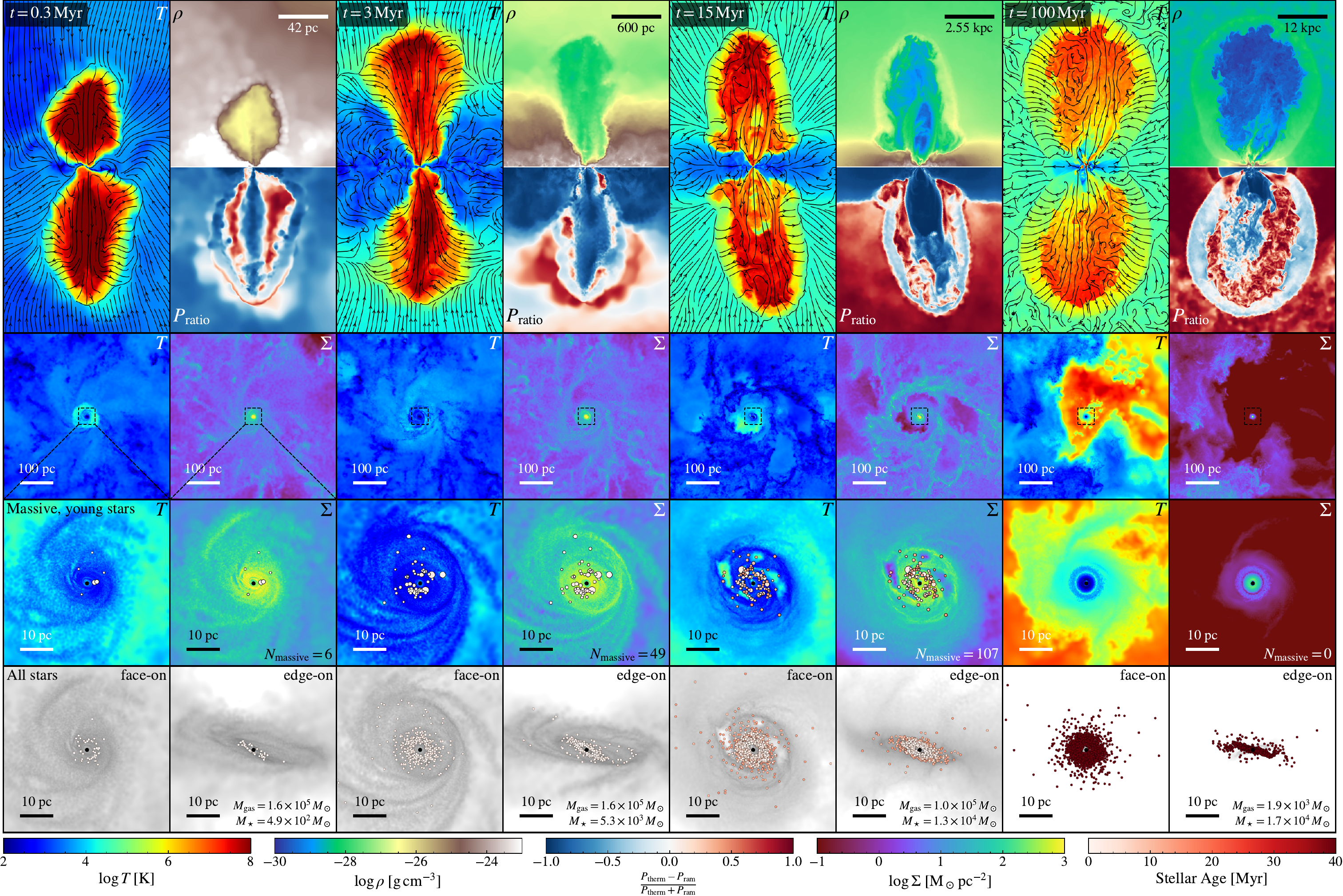}
 \caption{{\it Top row}: Edge-on slices of the gas temperature, density, and the normalised contrast between thermal and ram pressure, $P_{\rm ratio}=(P_{\rm thermal}-P_{\rm ram})/(P_{\rm thermal}+P_{\rm ram})$, shown at different spatial scales and stages of jet propagation as the jet interacts with the CND, ISM, and CGM. Streamlines indicate the gas velocity field. {\it Second row}: Face-on projections of the gas temperature ({\it left}) and surface density ({\it right}) within a $500\times500\times100\ {\rm pc}^3$ box at the same instances as in the top row. {\it Third row}: Same as the second row, but showing a zoomed-in view within a $(50\, {\rm pc})^3$ box. Dots mark the positions of massive, young stars that contribute to stellar feedback; their colours indicate stellar age, while their sizes scale with stellar mass. {\it Bottom row}: Face-on ({\it left}) and edge-on ({\it right}) distributions of all newly formed stars. The marker sizes are fixed, and younger stars are plotted on top of older stars. The total mass of young stars and gas within the $(50\, {\rm pc})^3$ box is indicated for different times considered. See Section~\ref{sec:evolution} for further details. }
\label{fig:jet-evolution}
\end{figure*}
\section{Results}
\label{sec:results}
\subsection{Simulation overview}
\label{sec:overview}
Figure~\ref{fig:main} shows key properties of the simulated dwarf galaxy, including a schematic of our sub-grid BH accretion and jet feedback model. To be able to self-consistently track the non-linear coupling between physical processes across a vast range of spatial scales, the simulation resolves the spatial scales from the galactic nuclear region ($\lesssim0.01$~pc) surrounding the IMBH to the large-scale CGM ($\sim100$~kpc), over $100$~Myr.

The gas distribution in the ISM (panels {\it (a)} and {\it (b)}) exhibits a multiphase, turbulent structure due to non-equilibrium cooling, self-gravity and stellar feedback. The gravitational potential of the compact NSC helps to funnel gas from the turbulent ISM onto a CND, with a characteristic $\sim 10$~pc  radius around the central IMBH. The NSC also facilitates angular momentum transfer from the CND through gravitational torques, promoting the circularisation of inflowing gas onto the accretion disc \citepalias{Shin+2025}. The characteristic CND radius is set by the circularisation radius of the inflowing gas, $R_{\rm circ}\sim j^2/(G M_{<R})$, and therefore depends on the enclosed mass profile of the NSC. 

In the CND region (panels {\it (c)-(e)}), the gas is Toomre unstable at $\gtrsim 1$~pc and forms stars {\it in-situ} within a disc-like structure \citepalias{Shin+2025, Shin+2026}. Massive in-situ stars produce FUV/EUV photons and SNe, which significantly affect the CND and gas inflows to the IMBH.

At $r<R_{\rm ref}$, the gas cell sizes decrease toward the IMBH according to the super-Lagrangian refinement scheme. In the innermost 5~pc (panel {\it (f)}), the spatial resolution reaches $\lesssim 0.01$~pc, while the self-gravity radius of the $\alpha$-disc is $0.1-0.5$~pc throughout the simulation. The schematic representation in panel \textit{(g)} illustrates that the inflowing gas feeds the accretion disc, while the coupled BH--disc system evolves through accretion and relativistic torques. The jet power responds self-consistently to the evolving accretion flow and BH spin, and the jet is launched along the instantaneous BH spin axis. 

As shown in panel {\it (h)}, AGN-driven jet outflow has very high temperature ($\gtrsim 10^8$~K). Nevertheless, the CND survives, remains cold ($\lesssim 100$~K) and continues to feed the BH. Panel {\it (i)} places these nuclear outflows in their galactic-scale context. The velocity streamlines highlight the bipolar nature of the outflows emerging from the central IMBH, together with more complex motions in the surrounding cooler gas. The cold and warm gas, shaped by the jets, their backflows, and individual nuclear SN explosions (marked with blue star symbols), in turn influence the propagation of the jet-driven outflows. By $t \simeq 40$~Myr, the jets have inflated hot bipolar cavities extending $\sim 20$~kpc into the CGM, as shown in panel {\it (j)}. The jet lobes subsequently expand to reach the virial radius by $t \sim 100$~Myr.

Panel {\it (k)} shows the projected thermal X-ray emission ($2-7$~keV; {\it blue}) overlaid with the predicted synchrotron surface brightness at $144\,{\rm MHz}$ ({\it pink}). The X-ray emission was estimated from the thermal Bremsstrahlung continuum of the simulated gas. We calculated the synchrotron emission following \citet{HK+2014}, interpreting the hydrodynamic lobe pressure as an effective pressure supplied by relativistic electrons and a randomly oriented magnetic field, such that $p=(U_{\rm e}+U_B)/3$. We adopted a fixed magnetic-to-electron energy-density ratio of $U_B/U_{\rm e}=0.1$ and a power-law electron energy distribution with index $q=2.2$, yielding an emissivity proportional to $p^{1.8}\nu^{-0.6}$. We restricted the radio emission to cells with a passive jet-tracer fraction $\phi_{\rm jet}\geq0.01$. We additionally accounted for free--free absorption by intervening thermal gas when integrating the radio emission along the line-of-sight\footnote{Neither the magnetic field nor the relativistic-electron population is explicitly evolved in our hydrodynamic simulations. The adopted prescription attributes the lobe pressure entirely to relativistic electrons and magnetic fields, neglecting any separate pressure contribution from thermal gas or non-radiating particles, as well as radiative ageing. Our predicted radio luminosities should therefore be regarded as optimistic estimates under these simplifying assumptions.}. The resulting map shows two extended radio lobes connected by a bright, narrow jet. The lobe interiors exhibit a series of radio-bright knots along the jet axis, tracing recollimation shocks produced as the expanding jet is confined by the surrounding cocoon pressure. In contrast, the X-ray emission is concentrated along the outer lobe boundaries and terminal caps, where ambient gas is heated and compressed by the jet-driven bow shocks.

 \begin{figure*} \includegraphics[width=0.9\textwidth]{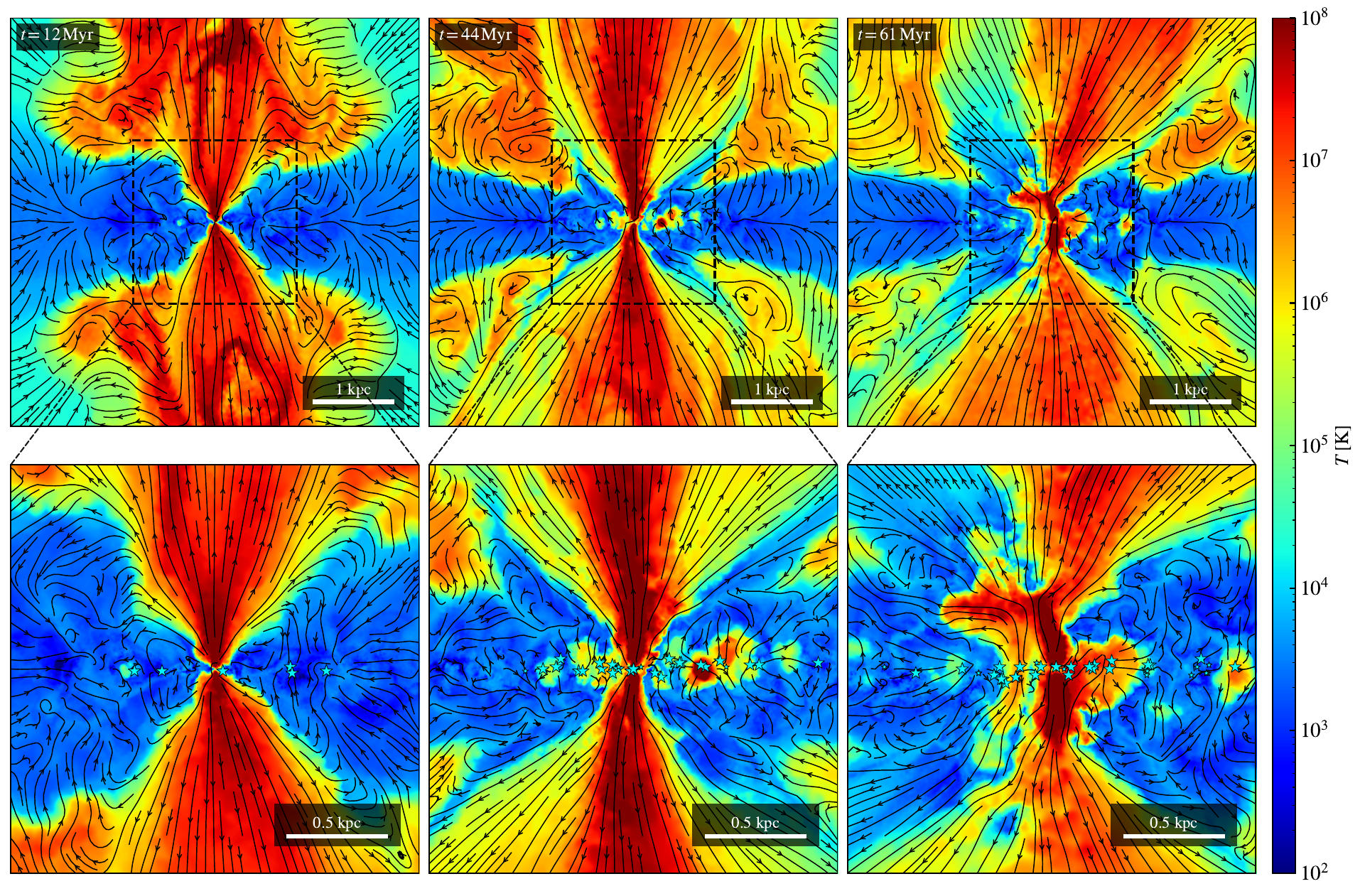}
 \caption{Edge-on gas temperature slices of the galaxy at three different characteristic times. The {\it top} panels show the central region, which is 5~kpc on a side, while the {\it bottom} panels provide zoomed-in views of the 2~kpc on a side region enclosed by the dashed boxes in the upper panels. {\it Black} lines indicate gas streamlines. {\it Star symbols} mark the locations of SN explosions; larger symbols indicate recent SNe ($\le 1$~Myr) closer to the slice plane, while smaller symbols correspond to those farther from the plane. At early times, the hot jet launched from the central IMBH propagates along the bipolar direction perpendicular to the galactic disc. As the system evolves, however, jet-driven backflows and SN feedback disturb the cold gas surrounding the disc and generate complex multiphase flows. At later times, the inhomogeneously distributed cold gas and SN blast waves obstruct or deflect the jet propagation, resulting in an increasingly asymmetric jet morphology. See Section~\ref{sec:slice} for further details.
}
\label{fig:Tslice-large}
\end{figure*}

 \begin{figure*} \includegraphics[width=\textwidth]{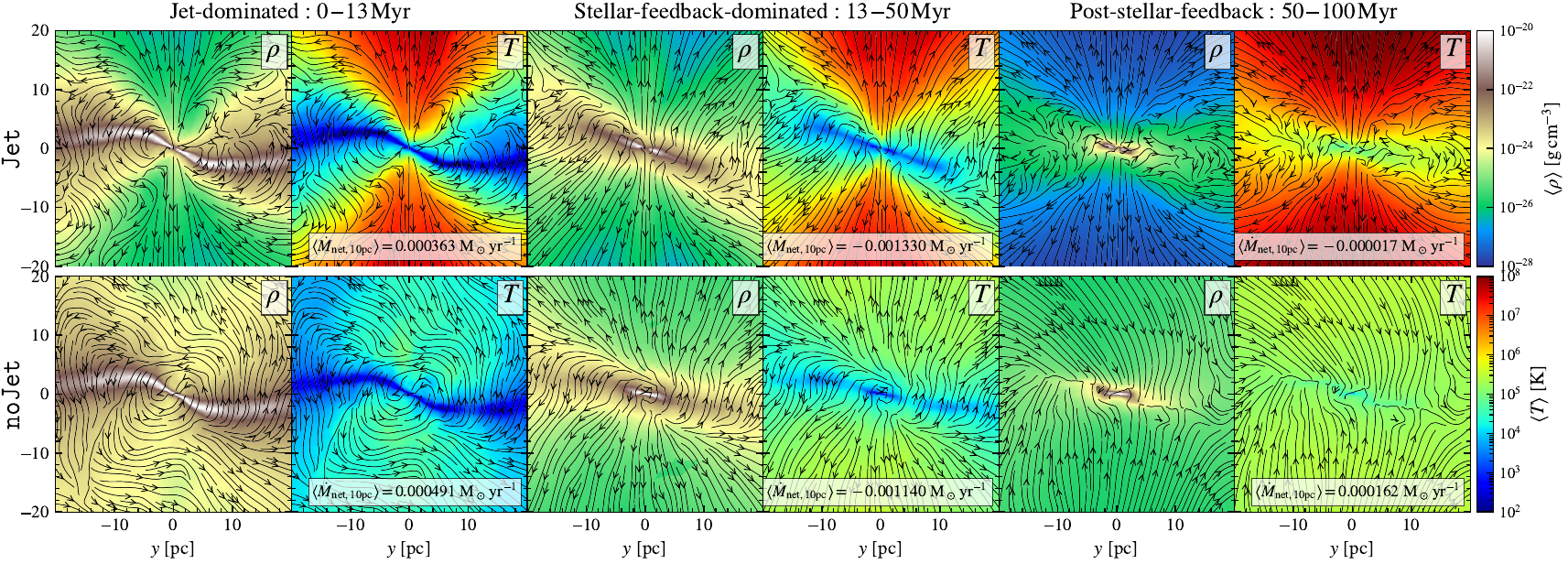}
 \caption{Time-averaged edge-on slices of the gas density and temperature with overplotted streamlines around the CND, taken through a plane containing the BH, comparing the run with jet feedback ({\it top} row) and the run without jet feedback ({\it bottom} row). From left to right, the panels show the time-averaged slice over the `jet-dominated' phase ($0-13$~Myr), the `stellar-feedback-dominated' phase ($13-50$~Myr), and the `post-stellar-feedback' phase ($50-100$~Myr). The value shown at the bottom of each temperature panel gives the mean mass inflow rate in a 10~pc shell measured over the corresponding evolutionary phase.
 See Section~\ref{sec:slice} for details.}
\label{fig:slice-cnd}
\end{figure*}

\subsection{Jet lobe propagation through the galactic disc and CND evolution}
\label{sec:evolution}
Figure~\ref{fig:jet-evolution} shows the propagation of the jet and the resulting evolution of the gas and stellar structures across multiple spatial scales at $t=0.3, 3, 15$ and $100\ {\rm Myr}$ after initial jet launching. The topmost edge-on slices show the gas temperature and streamlines over a spatial range that increases with time. The adjacent panels show the gas density and the normalised contrast between thermal and ram pressure, $P_{\rm ratio}=(P_{\rm thermal}-P_{\rm ram})/(P_{\rm thermal}+P_{\rm ram})$ \citep{Bourne+Sijacki2017}. The second row presents gas temperature and surface density projections over the $500\ {\rm pc}$ scale at all epochs. The $50~{\rm pc}$ scale projections and stellar maps below connect this gas response to star formation and feedback in the galactic centre.

At $t=0.3$~Myr, shortly after the jet is launched, hot lobes with temperatures of  $\sim 10^{8}$~K form within the cold surrounding ISM. The high temperature of the lobes indicates that the directed kinetic energy of the jet is rapidly thermalised via terminal and internal shocks. The resulting overpressured cocoon expands both along the jet axis and in the lateral direction, as shown by the sharp temperature transition around the lobes and the outward-bending streamlines in the upper slice. 

At $t=3$~Myr, the jet breaks out of the galactic disc and begins to propagate into the CGM. Backflows from the lobe tips and large-scale internal circulation also become prominent. At $t=15$~Myr, the lobe interior remains hot at $\gtrsim10^{7-8}$~K, while the initially relatively smooth temperature and density distributions develop pronounced internal structure spanning densities from $10^{-27}-10^{-30}$~g~cm$^{-3}$. The complex streamline circulation and irregular lobe boundaries indicate that backflows, hydrodynamic instabilities, and mixing with the ambient gas have become increasingly important.

By $t=100$ Myr these processes have produced a highly inhomogeneous internal structure within the lobes. This is particularly evident on the left side of the upper lobe where SN-driven outflows have lifted cold dense gas from the galactic disc into the low-density jet lobe. The entrained gas then interacts and mixes with the hot diffuse jet material and creates a strongly multiphase structure with substantial variations in temperature, density, and pressure within the lobes. As the jet power declines, the expansion of the hot cocoon slows down, while the outer shock continues to propagate outwards, driven by the energy deposited during the earlier phase of jet activity. Consequently, the shock front moves progressively farther from the cocoon boundary, leaving a broad layer of shocked ambient gas between them. The presence of the jet-driven shock at $t=100$~Myr is further confirmed by our analysis of the Mach number distribution (see Section~\ref{sec:mollweide} and Figure~\ref{fig:mollweide}).

In the second row, the large-scale temperature face-on projections show the lateral shock as it propagates beyond the lobes into the ambient ISM and reaches a radius of approximately $50$~pc within the first $0.3$~Myr with $T\sim10^5$~K. Although the shock-heated gas cools rapidly, stellar feedback drives temporal variations in the accretion rate and hence jet power. The resulting recurrent jet activity continuously launches shocks into the CND and surrounding ISM ($r<100$ pc), maintaining elevated gas temperatures. Together with the bow shock advancing along the jet axis, the laterally propagating shocks allow the jet to distribute energy well beyond the lobes and heat the surrounding ISM over scales of tens to hundreds of parsecs. After $0.3$~Myr, the lateral shock loses its initially circular shape and becomes increasingly asymmetric as it propagates through the inhomogeneous ISM.

The zoomed-in projections of the central 50 pc, together with the stellar distributions shown in the bottom panels, illustrate how the ISM responds to jet feedback and how this response is connected to star formation and stellar feedback within the CND. A direct comparison of the ISM and CND evolution between the simulations with and without the AGN jet is presented in Appendix~\ref{appendix:ISM_Jet-noJet}.

Star formation remains active within the CND even after the onset of jet feedback, demonstrating that the launching of the jet does not immediately remove the cold, dense gas from the nuclear region or quench star formation. BH accretion and jet feedback reduce the gas density in the innermost CND, leaving the disc gravitationally stable within $r\lesssim0.1$ pc. Star formation instead occurs predominantly along the disc structure at $r\sim1$–$10$ pc and continues for several tens of Myr (see Section~\ref{sec:sfr}). By $t=15$ Myr, the number of massive stars has increased to approximately 100, and both star formation and stellar feedback become increasingly active within the CND. Young massive stars photoionise the surrounding gas, while SN explosions heat the gas, disrupt dense structures, and drive strong outward gas motions from the nuclear region (see Section~\ref{sec:slice}). This redistribution of gas modifies the density structure of the CND and the gas inflow towards the BH, leading to temporal variations in the BH accretion rate and jet power (see Appendix~\ref{appendix:BH}).

By $t=100$ Myr, the formation of young massive stars within the CND has ceased, and stellar feedback activity has substantially weakened. The CND has lost nearly all of its initial gas mass due to sustained stellar feedback, retaining only approximately 1\% of its original mass. The cumulative effects of stellar feedback over several tens of Myr have also left the surrounding ISM hot out to radii of several hundred parsecs, suppressing the supply of gas to the CND and preventing its efficient replenishment.

 \begin{figure*} \includegraphics[width=\textwidth]{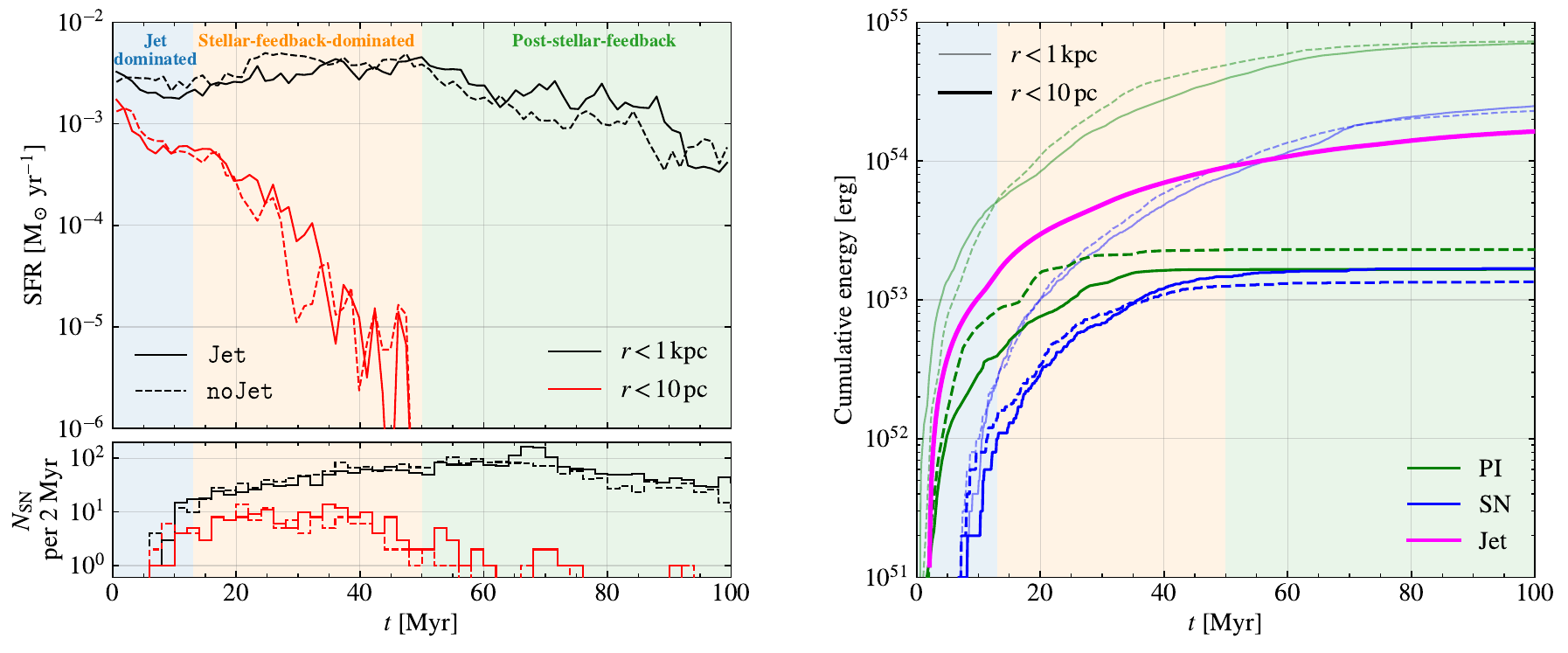}
 \caption{
 Time evolution of star formation ({\it upper-left} panel), number of SNe ({\it lower-left} panel), and the cumulative injected energy ({\it right} panel) within $r<1$ kpc and $r<10$ pc. {\it Solid} and {\it dashed} curves correspond to the simulations with and without an AGN jet, respectively. The right panel shows the cumulative energy supplied by photoionisation (PI; {\it green}), SNe ({\it blue}), and the jet ({\it magenta}). The {\it shaded} regions mark the `jet-dominated' phase, the `stellar-feedback-dominated' phase, and the period following the cessation of central stellar feedback. Overall, the jet modulates star formation through the competing effects of gas compression and shock heating without substantially altering the long-term decline in the SFR driven by stellar feedback. In terms of the cumulative energy budget, photoionisation dominates on galactic scales, while the jet supplies an amount of energy comparable to that injected by SNe. See Section~\ref{sec:sfr} and \ref{sec:energy} for further details.}
    \label{fig:SFR}
\end{figure*}

 \begin{figure*}
\includegraphics[width=\textwidth]{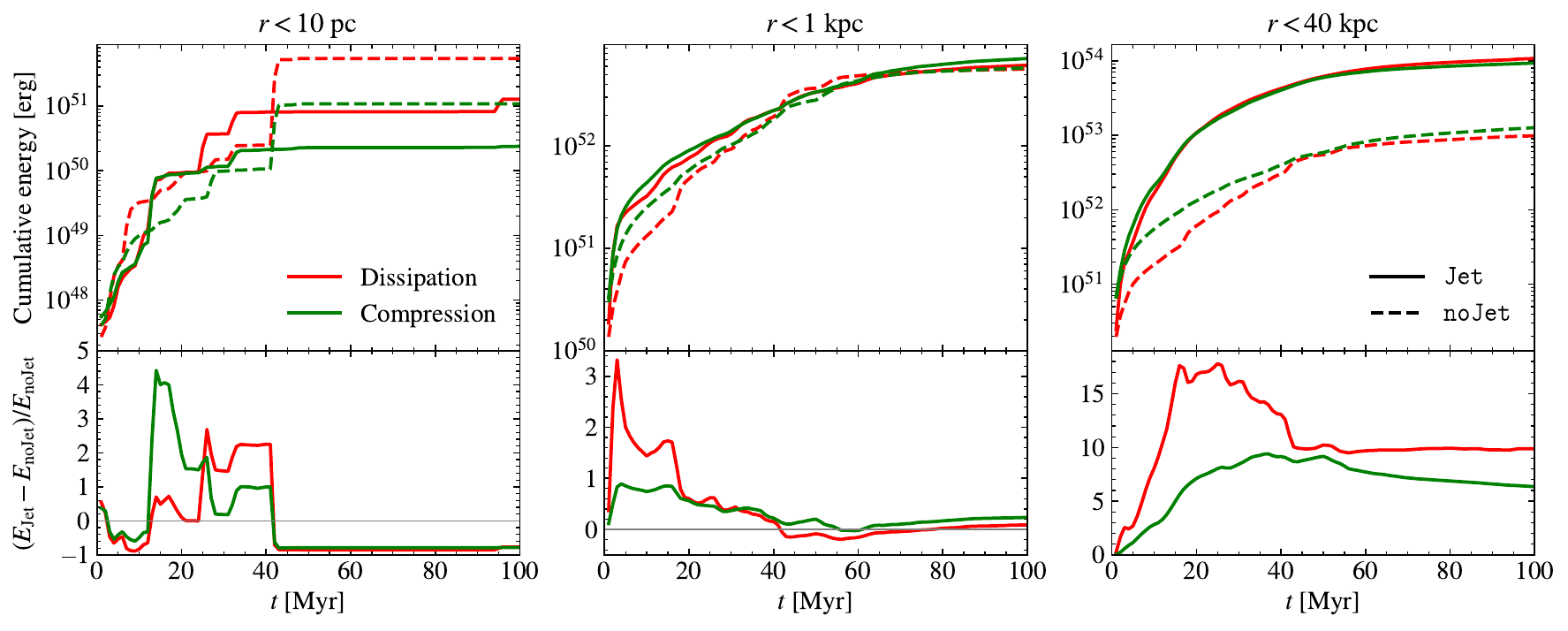}
    \caption{Cumulative heating by shocks with $\mathcal{M}\geq1.1$ in the simulation with the AGN jet ({\it solid} lines) and without a jet ({\it dashed} lines), separated into irreversible dissipation ({\it red}) and adiabatic compression ({\it green}). The three columns show gas within $r<10$~pc, $r<1$~kpc, and $r<40$~kpc, respectively, with distances measured relative to the BH. The upper panels show the heating rates integrated over time using snapshots sampled at $1$~Myr intervals. The lower panels show the fractional differences between the two runs for each component, $(E_{\tt Jet}-E_{\tt noJet})/E_{\tt noJet}$. Within the central kpc, SN-driven shocks in the run without the AGN jet produce cumulative energy dissipation comparable to that from the combined jet- and SN-driven shocks in the run with the jet, whereas in the CGM, jet-driven shocks dominate the energy dissipation. See Section~\ref{sec:energy} for further details.}
    \label{fig:e_shock}
\end{figure*}

\subsection{Coupled evolution of jet and SN-driven outflows}
\label{sec:slice}
Figure~\ref{fig:Tslice-large} shows the gas temperature distribution and flow structure viewed edge-on at three representative times in the jet evolution, i.e. at $t=12$, $44$, and $61$~Myrs. The temperature slices are taken through a plane containing the BH, and the streamlines indicate the gas-flow direction. The upper panels show the larger-scale evolution within a box 5~kpc on a side, centred on the BH, while the lower panels provide zoomed-in views of the central region 2~kpc on a side. Star symbols in the lower panels mark SN events that occurred during the preceding 1 Myr. SNe located within 500 pc of the slice plane are represented by large star symbols, whereas those farther from the plane are shown with smaller symbols.

At $t=12$~Myr, the hot jet launched from the central BH rapidly expands in the bipolar direction perpendicular to the galactic disc, while a large-scale backflow that compresses the gas near the disc begins to develop. In particular, the strong velocity shear between the fast jet and the slower, colder disc gas gives rise to Kelvin-Helmholtz instabilities, causing the jet material to `curl' back toward the disc. 

At later times, as shown in the middle panels, several vortex structures consequently develop above the disc. Cool/warm gas with temperatures of $\sim10^3$~K becomes confined in an X-shaped structure between the outward-propagating jet and the vortices produced by the returning flow. At the same time, spatially intermittent SNe in the disc generate hot bubbles and expanding flows away from the disc, locally opposing the jet-induced backflows. As these SN-driven motions become superposed on the large-scale jet-driven flow, the cold gas in the central region is fragmented and compressed, with some of it displaced away from the disc. As a result, an asymmetric multiphase structure develops across the entire central region (see lower middle panel).

At $t=61$~Myr, the thermodynamics of the innermost galactic region, shaped by the previous jet and SN activity, clearly influences the subsequent jet propagation. Cold, dense gas structures produced during the preceding evolution act as obstacles to the jet, whereas relatively low-density, pre-heated regions provide channels through which the jet can propagate more easily. In addition, high-pressure SN-driven outflows can further alter the jet trajectory. As a result, the jet preferentially propagates along paths of lower resistance or is deflected upon interacting with cold gas, evolving away from its initially more ordered bipolar morphology into a strongly asymmetric structure. The jet injection direction remains within $4^\circ$ of its initial orientation throughout the 100~Myr evolution, indicating that the changes in jet morphology arise primarily from interactions with the surrounding multiphase ISM rather than from changes in the injection direction. Thus, while the AGN-driven jet heats and restructures the multiphase ISM, the resulting spatial re-distribution of cold gas in turn regulates the subsequent direction of jet propagation and the efficiency of energy transport \citep[see also][]{Mukherjee+2018, Talbot+2022}.

We now seek to identify quantitative trends in physical processes shaping the innermost gas kinematics. We find that our simulations can be split into three phases: the `jet-dominated' phase ($0-13$~Myr), the `stellar-feedback-dominated' phase ($13-50$ Myr), and the `post-stellar-feedback' phase ($50-100$ Myr). For each phase, Figure~\ref{fig:slice-cnd} compares the time-averaged density and temperature distributions as well as gas velocity density-weighted streamlines in the simulations with and without a jet.

During the early phase ($0-13$~Myr), the jet carves out hot, low-density bipolar channels immediately above and below the CND. In the process, dense gas surrounding the disc is compressed, while circulation develops along the interface between the jet and the ambient gas, with some material flowing back toward the central region. In contrast, no such hot bipolar channel forms in the simulation without a jet, where the gas dynamics is instead dominated by rotation within the NSC potential, together with local circulating flows. Both simulations exhibit net inflow at broadly comparable rates during this phase.

During the `stellar-feedback-dominated' phase ($13-50$~Myr), the energy and momentum injected by SNe perturb the gas flow around the disc and drive heated gas away from it. Most of the streamline topology is shaped by stellar feedback processes, regardless of the presence or absence of the jet. However, some subtle differences in the CND structure emerge depending on whether the jet is present in the simulation. As we will discuss in the following section in more detail, the enhancement and suppression of star formation occur at different times in the two models, leading to corresponding differences in the timing of stellar-feedback injection. Also, additional inflow driven by the jet-induced backflow supplies more gas to the CND. Consequently, during this phase, the CND in the simulation with the jet is more massive and colder, although the differences in the SFR remain relatively small (see Section~\ref{sec:sfr}).

In the late phase ($50-100$~Myr), after the burst of SN explosions, the contrast between the two models becomes particularly pronounced. The CND survives and continues to feed the BH in both simulations. In the simulation with the jet, this sustains jet activity throughout this phase, driving a predominantly bipolar outflow, while the gas in the galactic disc is turbulent and affected by the jet-induced backflows (see also Appendix~\ref{appendix:ISM_Jet-noJet}). By contrast, the gas around the CND in the simulation without the jet remains relatively cool and dense, with the flow around it predominantly directed inwards.

\subsection{Star formation history: the role of jet-induced compression, stellar feedback and jet-driven backflows}
\label{sec:sfr}
Figure~\ref{fig:SFR} compares the SFR with the cumulative energy injected by the jet and stellar feedback on different spatial scales. We mark with shaded bands the three evolutionary phases, the `jet-dominated' phase, the `stellar-feedback-dominated' phase and the `post-stellar-feedback' phase - which are defined based on qualitative changes in the gas kinematics and flow morphology in the galactic centre, as seen in the time-averaged velocity streamline maps shown in Figure~\ref{fig:slice-cnd}. During the first $\sim 13$~Myr, star formation and SN activity in the central region have not yet fully developed, and the jet acts as the dominant energy source. As the number of massive stars that form in the central region increases and these stars begin to explode as SNe, stellar feedback dominates the central gas kinematics from approximately $13-50$ Myr. At $t\gtrsim50$ Myr, new star formation within the central $10$~pc has effectively ceased as the inflow into the galactic centre is largely quenched.

The simulations with and without the jet exhibit a broadly similar long-term evolution of the SFR, with AGN jet feedback having only a minor impact on the SFR within $r<10$~pc. In this region, the SFR initially reaches $\sim10^{-3} \msun\,$yr$^{-1}$, but declines by approximately two orders of magnitude between $t\sim20$ and 45~Myr owing to the cumulative effects of stellar feedback, which we illustrate by plotting the number of SN explosions in the lower-left panel. Star formation in the central region effectively ceases after $t\sim50$~Myr. In contrast, the SFR within $r<1$ kpc remains at a few $10^{-3}\msun$yr$^{-1}$ for the first $\sim50$~Myr before declining gradually. Although the two simulations therefore show similar long-term star formation histories, the jet appears to modulate star formation over shorter timescales, with some uncertainty arising from stochastic variations in the SFR\footnote{An initial enhancement ($\lesssim 5$~Myr) followed by a suppression of star formation is also consistently seen in additional simulations incorporating AGN jet feedback and exploring different initial NSC masses we have performed.}.

During the first $\sim5$ Myr, the SFR is slightly higher in the simulation with the AGN jet. This modest enhancement results from compression of the cold, dense gas by the jet, a mechanism similar to that proposed previously \citep{ZubovasBourne2017, Mukherjee+2018, Bourne+Sijacki2021}. Subsequently, shock heating by the jet raises the temperature of the CND and the surrounding ISM, resulting in a somewhat lower SFR in the jet run. At later times, however, this trend reverses. Backflows generated by the jet drive gas towards the galactic centre and compress the CND and galactic disc from above and below, leading to renewed enhancement of star formation (see Figure~\ref{fig:slice-cnd}). The timing of this enhancement differs between the CND and the $r<1$~kpc region. As discussed in detail below, backflows enable the CND to retain more gas for longer, ultimately yielding an in-situ stellar mass of $1.57\times10^4\msun$ in the jet run, comparable to the stellar mass of $1.48\times10^4\msun$ in the run without a jet.

\subsection{Energy injection by stellar and AGN jet feedback: shock compression and dissipation in the ISM and CGM}\label{sec:energy}

The right-hand panel of Figure~\ref{fig:SFR} compare the cumulative energy required to maintain photoionised gas with the cumulative energy injected by SNe and the jet in the simulations with and without the AGN jet\footnote{In our simulations, photoionisation feedback is implemented by imposing a temperature floor of $10^4$~K within the estimated Str\"omgren regions \citep[see][]{Smith+2021}. We therefore estimate the photoionisation ``maintenance'' energy by assuming that photoionisation heating compensates for the net cooling losses of this gas. At each snapshot, sampled at intervals of $0.1$~Myr, we select gas with a valid photoionisation source identifier within 10 and 1000~pc from the IMBH. To reduce contributions from gas heated by SNe or other processes, we exclude gas whose specific internal energy exceeds $1.05\times10^4$~K \citep{Smith+2021}. We estimate the cooling losses using the cooling times provided by {\sc Grackle}, sum the loss rates over the selected gas undergoing net cooling, and integrate them forward in time from the first analysed snapshot using the trapezoidal rule. This quantity estimates the cumulative energy needed to offset cooling losses, rather than the total stellar ionising radiation budget or the thermal energy retained by the gas. It does not include expansion work or energy transport associated with gas inflows and outflows.}. For reference, the initial gravitational binding energies of the gas within 10~pc, 1~kpc, and 40~kpc are approximately $1.4\times10^{52}$, $2.4\times10^{54}$, and $9.5\times10^{54}$~erg, respectively. However, the total energy available relative to the gravitational binding energy, or the relative energy budgets of different feedback processes, does not directly translate into their thermodynamic or dynamical impact on the surrounding gas. The jet transports most of its energy perpendicular to the galactic disc.

Within $r<1$~kpc, photoionisation provides the largest cumulative energy budget throughout the evolution, reaching $\sim7\times10^{54}$~erg by $t=100$~Myr. Within the same region, the cumulative energy injected by SNe continues to increase until late times and reaches $\sim 2.49 \times 10^{54}$~erg. This is comparable to the total energy supplied by the jet of $\sim 1.63 \times 10^{54}$~erg. Within $r<10$~pc, cumulative effects of photoionisation and SNe are again comparable at late times, with photoionisation feedback especially important at early times ($t \lesssim 40$~Myr), while nominally the total jet injected energy is the largest contributor to the total feedback energy budget.
However, similar cumulative `injected' energies (i.e. the total energy budgets potentially available) do not imply that the different feedback processes have comparable thermodynamic effects on the surrounding gas. The jet transports most of its energy perpendicular to the galactic disc. After breaking out of the disc, it rapidly propagates and carries energy into the lobes (where it may be stored for extended periods of time as thermal and kinetic energy) and the CGM. The fraction of the jet energy that couples directly to the cold dense gas in the CND and the galactic disc, e.g. through lateral shocks, is therefore likely to be limited. Note, however, that the jet-driven backflows compress the CND and the galactic disc and alter the kinematic (turbulent) structure of the gas, both of which affect the local gas cooling timescales. 

By contrast, photoionisation and SN feedback are distributed throughout the star-forming disc and can heat and disturb the dense ISM more effectively. Nonetheless, a substantial fraction of the photoionisation energy may also be lost through rapid radiative cooling. The actual impact of each feedback process is therefore determined not only by the total injected energy but also by several intertwined processes which ultimately determine the `effective' coupling efficiency with the ISM and CGM. This comparison still provides a useful perspective on the long-standing question of whether stellar feedback or AGN jets dominate the evolution of dwarf galaxies. Together, the spatial distributions of shocks and energy dissipation, as well as the distinct dynamical responses of the gas, demonstrate that stellar feedback and AGN jets act in different regions and through different physical mechanisms, rather than as interchangeable energy sources.

 \begin{figure*} \includegraphics[width=\textwidth]{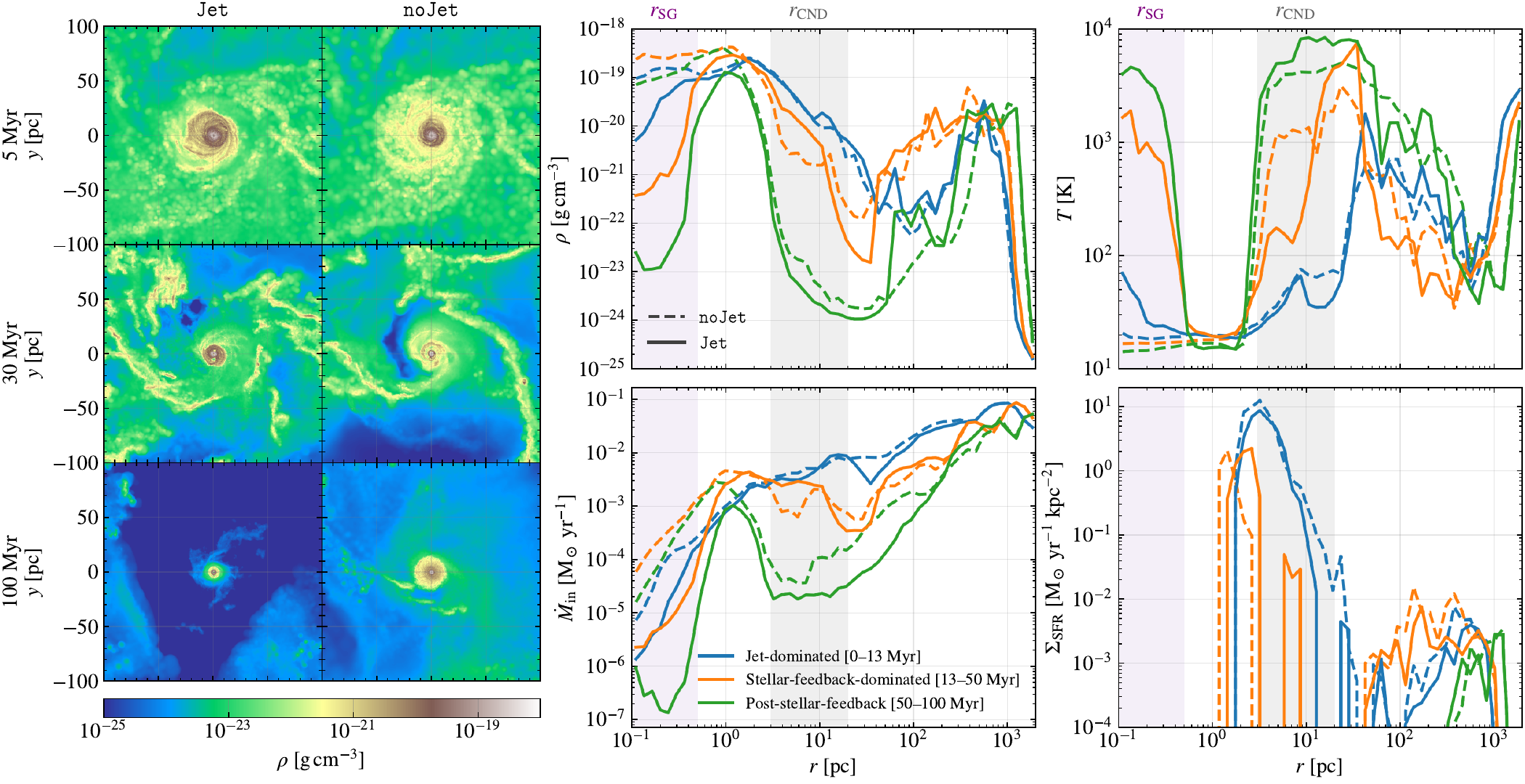}
\caption{{\it Left:} Face-on maps of the density-weighted gas density in a $200 \times 200\,{\rm pc}^2$ field centred on the BH, with a line-of-sight depth of $100\,{\rm pc}$. The columns show the simulations with and without the AGN jet, respectively. From top to bottom, the rows show snapshots at $5$, $30$, and $80\,{\rm Myr}$, representative of the `jet-dominated', `stellar-feedback-dominated', and `post-stellar-feedback' phases, respectively. All six maps share the same logarithmic colour scale. {\it Right:} Radial profiles of gas properties in the disc-like region, defined by excluding the bipolar cones within $45^\circ$ of the jet injection axis. The panels show gas density ({\it top left}), temperature ({\it top right}), mass inflow rate ({\it bottom left}), and SFR surface density ({\it bottom right}). Solid and dashed lines denote the simulations with and without the AGN jet, respectively. Each curve shows the median profile over one of three evolutionary phases, the `jet-dominated' phase ($0$--$13\,\mathrm{Myr}$, {\it blue}), the `stellar-feedback-dominated' phase ($13$--$50\,\mathrm{Myr}$, {\it orange}), and the `post-stellar-feedback' phase ($50$--$100\,\mathrm{Myr}$, green). The {\it purple} and {\it grey} bands mark the self-gravity radius of the accretion disc ($r_{\rm SG}$) and the characteristic radial extent of the CND ($r_{\rm CND}$), respectively. Jet feedback reshapes where and when stars form in the CND. Jet-driven backflow compresses gas near the CND boundary and can locally promote star formation, while jet heating reduces the inflow that replenishes the CND. See Section~\ref{sec:prof} for further details.}
\label{fig:prof}
\end{figure*}

To quantify this further, we now turn to analysing the energetic contributions from shocks, which reveal where and when the gas is compressed and energy is thermalised. We use the {\sc Arepo} shock finder developed by \citep{Schaal+Springel15}, which detects converging flows and evaluates thermodynamic jumps across shock regions. Following the distinction discussed by \cite{Bourne+Sijacki2021}, we measure the thermal energy generated through irreversible dissipation and adiabatic compression at shocks; note that these do not represent the net thermal energy retained by the gas, since subsequent expansion and cooling are not subtracted. Figure~\ref{fig:e_shock} shows the time evolution of the cumulative dissipation and compression energies within radii of 10~pc, 1~kpc, and 40~kpc for the simulations with and without an AGN jet. Since the SFRs evolve similarly in the two simulations, differences between the two runs can be interpreted, to a first approximation, as the effect of the jet, allowing us to assess how it couples to the ISM. 

The differences between the two models depend strongly on the spatial scale examined. Within the central 10~pc, shocks in the AGN jet simulation initially produce larger cumulative energies, but this ordering reverses at approximately 40~Myr. This reversal coincides with the stronger central star formation activity in the no AGN jet run (see Figure~\ref{fig:SFR}), due to a contribution from the associated SNe. The denser central environment in this model may also affect how effectively SN-driven shocks interact with the surrounding gas. Meanwhile, the jet-driven lateral shock rapidly propagates beyond the CND, reaching radii greater than 50~pc within 0.3~Myr (see Figure~\ref{fig:jet-evolution}), and its contribution is more apparent within the larger, $r<1$~kpc aperture.

Within 1~kpc, dissipation and compression make comparable cumulative contributions. Both increase more rapidly in the AGN jet simulation at early times, consistent with the initial propagation of jet-driven shocks through the ISM. The no AGN jet run temporarily overtakes at intermediate times, particularly in dissipation. This behaviour is consistent with the generally higher SFR in this model between approximately 5 and 50~Myr (see Figure~\ref{fig:SFR} {\it black} lines) and the subsequent SN activity, which catches up with the early contribution from the jet-driven lateral shock by approximately 40 Myr. By 100~Myr, both components are somewhat higher in the AGN jet simulation, with cumulative dissipation and compression exceeding their no AGN jet counterparts by approximately 8.9\% and 23.5\%, respectively.

Within $40$~kpc, the difference between the two simulations is most striking. Cumulative dissipation peaks at about 18 times the no AGN jet value between 15 and 30~Myr, then settles at about 10 times the no AGN jet value after 45~Myr. Cumulative compression reaches about 10 times the no AGN jet value around 40~Myr before gradually declining to about 6 times that value by 100~Myr. The cumulative excess in dissipation ($E_{\tt Jet}-E_{\tt noJet}$) is approximately $1.07\times10^{54}$~erg, equivalent to about 65 per cent of the $1.64\times10^{54}$~erg injected by the jet (see Figure~\ref{fig:SFR}). The sum of the cumulative dissipation and compression energies can exceed the cumulative injected jet energy, as also found by \cite{Bourne+Sijacki2021}. While dissipation measures the irreversible conversion of kinetic energy into heat, the compression term accumulates thermal energy gains without subtracting subsequent losses through adiabatic expansion. Energy can also be processed through successive shocks, further increasing the cumulative total. This analysis confirms that AGN jet feedback from an IMBH with a mass of $\sim 10^4\msun$, accreting at $\sim 2$--$3 \times 10^{-3}$ of the Eddington rate, is important (and cannot be neglected) on all spatial scales within our simulated dwarf system, with the most significant differences found in the CGM.

\subsection{Impact of jet feedback on the ISM}
\label{sec:prof}
Figure~\ref{fig:prof} compares the gas morphology and radial profiles in simulations with and without an AGN jet. The left panels show face-on maps of the density-weighted gas density at $5$, $30$, and $100$~Myr, chosen as representative epochs of the `jet-dominated' ($0$--$13$~Myr), `stellar-feedback-dominated' ($13$--$50$~Myr), and `post-stellar-feedback' ($50$--$100$~Myr) phases, respectively. The right panels show radial profiles of the density-weighted gas density and temperature, mass inflow rate, and SFR surface density as functions of distance $r$ from the BH. For the radial profiles, we restrict the analysis to a disc-like region by excluding the bipolar cones within $45^\circ$ of the jet injection axis. At each radius, we take the median over the snapshots in each phase.
The mass inflow rate is calculated using only gas with inward radial velocities.

The radial profiles of gas density and temperature exhibit particularly pronounced changes across $r_{\rm SG}$ and $r_{\rm CND}$, whose positions are indicated in the figure. The value of $r_{\rm CND}$ varies with the CND mass (see Figure~\ref{fig:jet-evolution} for its evolution). In both simulations, cold and dense gas is concentrated within $r_{\rm CND}$. During the initial `jet-dominated' phase ($0-13$~Myr), the thermodynamic properties, mass inflow rates, and SFRs of the gas remain broadly similar between the two simulations, except at $r<0.4$~pc, where the gas is directly affected by jet injection. In both simulations, star formation occurs primarily at $r\sim1-10$~pc. However, as previously shown in Figure~\ref{fig:slice-cnd}, near the CND boundary at $r\sim8-20$~pc, jet-driven backflows maintain somewhat higher gas densities and lower temperatures.

During the `stellar-feedback-dominated' phase ($13-50$~Myr), gas evolution is governed primarily by SN-driven outflows, which interact with jet-driven backflows to produce a complex and spatially inhomogeneous multiphase medium in the nuclear region. The CND gas density decreases over time, particularly at $r\sim2-10$~pc, where active star formation occurred during the preceding phase. Although the difference in SN energy injection between the two runs is relatively small during this phase, jet-driven gas flows and pressure support allow the CND to remain denser and colder. However, near the outer boundary of the CND, cooling times become longer, and the effects of jet-driven lateral shock heating become prominent again. During this phase, strong turbulence driven by stellar feedback redistributes the CND gas, increasing both the gas density and mass inflow rate near the BH relative to the preceding phase.

During the `post-stellar-feedback' phase ($50-100$~Myr), star formation and feedback activity in the central region weaken substantially, but the structural differences established during the preceding phases persist. In both simulations, the gas density decreases sharply, and the temperature rises beyond $r\sim1$~pc, while star formation within the central several tens of parsecs ceases. During this phase, the mass inflow rate in the simulation with the AGN jet is lower across nearly the entire region within $r\sim100$~pc. The jet propagates through low-density channels opened by SNe and helps maintain the hot gas surrounding the CND (see Appendix~\ref{appendix:ISM_Jet-noJet}). The resulting persistence of hot gas contributes to the lower inflow rates, slowing the replenishment of the CND and delaying the next episode of star formation.

Overall, the impact of the jet on the CND and ISM affects both the spatial and temporal distribution of star formation and cannot be described as a unidirectional effect arising solely from heating or pressurisation. Direct jet injection and lateral shocks heat the gas and suppress mass inflow near the BH and beyond the outer boundary of the CND, whereas the jet-driven backflow compresses the gas near the CND boundary, maintaining a denser and colder gas reservoir and promoting star formation. These effects persist even after stellar feedback in the central region has weakened, reducing the gas supply to the CND while promoting star formation on larger scales at later times.

 \begin{figure*} \includegraphics[width=\textwidth]{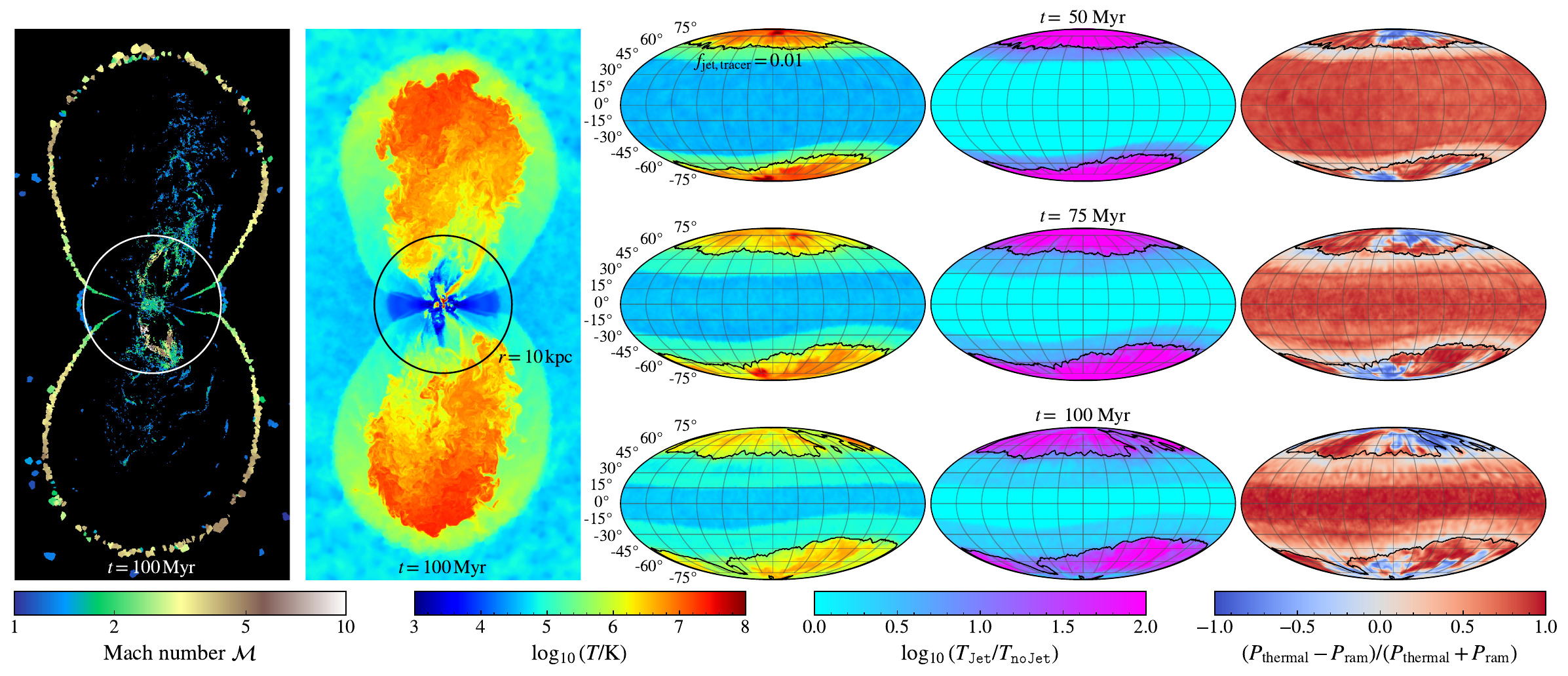}
 \caption{{\it Left two panels}: Edge-on maps of the Mach number and gas temperature at $t=100~$ for the AGN jet simulation. The Mach number map is averaged along the line-of-sight over shocked gas cells ($\mathcal{M}\geq1.1$) within a 1 kpc-thick slab, weighted by the path length through each cell. The circles mark $r=10~{\rm kpc}$. {\it Right}: Mollweide projections of a shell centred at $r=10~{\rm kpc}$ with a width of $\Delta r=1~{\rm kpc}$. From top to bottom, the rows show $t=50$, $75$, and $100~{\rm Myr}$. From left to right, the columns show the density-weighted temperature, the logarithmic temperature ratio between the simulations with and without the AGN jet, and the pressure contrast, $(P_{\rm thermal}-P_{\rm ram})/(P_{\rm thermal}+P_{\rm ram})$. Black contours mark a jet tracer fraction of $0.01$. The ram-pressure-dominated channel feeds hot, thermally supported lobes whose expansion drives shocks into the surrounding gas. See Section~\ref{sec:mollweide} for details.
}
\label{fig:mollweide}
\end{figure*}

\subsection{Impact of jet feedback on the CGM}
\label{sec:mollweide}

Figure~\ref{fig:mollweide} presents the evolution of the CGM in the presence of the jet. The two {\it left-hand} panels show Mach number and gas temperature maps at $t=100$~Myr, while the {\it right-hand} panels show the time evolution of a Mollweide projection of a shell centred at $r=10$~kpc (with a width of 1~kpc), corresponding to approximately ten times the disc scale length. From left to right, the maps show the gas temperature, the temperature ratio relative to the no-AGN jet run, $T_{\rm jet}/T_{\rm noJet}$, and the normalised contrast between thermal and ram pressure,  $(P_{\rm thermal}-P_{\rm ram})/(P_{\rm thermal}+P_{\rm ram})$. The black contours mark the boundary at a jet tracer fraction of $f_{\rm jet}=0.01$ and illustrate the extent reached by the jet material. In the simulations without a jet, the CGM temperature is approximately $3\times10^4$~K.

The edge-on temperature slice at $t=100$~Myr shows two hot jet lobes extending above and below the galactic disc. In the corresponding Mach number map, shocks with Mach numbers of $\sim 2-6$ trace the outer rims of both lobes, outlining their expansion into the surrounding CGM. In general, shocked jet material (with jet fraction above $\sim 1$ per cent) is characterised by temperatures $\gtrsim 10^{7}$~K, while the shocked CGM material sits at $\sim 3 \times 10^5$ -- $10^6$~K. Several curved shock features of varying strength are also visible within the lobes. This internal structure reflects the changing path of the jet as interactions with the cold gas in the disc and SNe explosions deflect the jet and drive shocks at different locations within the lobes. This, together with internal circulation and mixing within the lobes, is the reason for the different morphologies of the northern and southern lobes and the irregularities along their boundaries. Note that the polar temperature at $r=10$~kpc decreases with time as the hottest lobe gas rises buoyantly beyond this radius,  while the declining jet power reduces the supply of newly thermalised jet material. 

The temperature-ratio maps show more directly how strongly the jet heats the gas relative to the simulation without the AGN jet. While near the equatorial direction $T_{\tt Jet}/T_{\tt noJet}\sim1$, the jet increases the gas temperature by approximately $10-100$ times in the polar regions. The fact that the heated regions extend well beyond the $f_{\rm jet, tracer}=0.01$ contour in some directions indicates that the heating is not limited to the direct transport or mixing of jet material. Shocks and compression waves driven by the expanding lobes can propagate into the surrounding CGM and transfer energy to gas containing little or no jet tracer. By $t=100$~Myr these disturbances extend to within approximately $15^\circ$ of the galactic disc plane.

The pressure-contrast maps reveal a structure consistent with the jet and lobe morphology shown in Figure~\ref{fig:jet-evolution}. Ram pressure dominates within the active jet channel where energy and momentum are directly injected, while the surrounding lobe interior is predominantly supported by thermal pressure. A relatively sharp transition between thermal-pressure-dominated and ram-pressure-dominated gas occurs near the outer boundary of the $f_{\rm jet, tracer}=0.01$ contour, where a narrow region with a modest excess of ram pressure can also be identified. This ram-pressure-dominated feature traces the shock front driven by the expanding lobe as it pushes the surrounding CGM. With time, the front expands towards lower latitudes and as the shock decelerates, its ram-pressure signature becomes progressively weaker.

\section{Discussion}
\label{sec:discussion}

\subsection{Regulation of the CND and BH evolution by stellar and AGN jet feedback}
Star formation and stellar feedback in the galactic disc regulate the gas supply to the CND, while the same processes within the CND govern the lifetime of its gas reservoir and the evolution of the BH accretion rate. In our simulations, the CND mass decreases from approximately $7\times10^{4}\msun$ to $10^{3}\msun$ following stellar feedback. Heating and rarefaction of the surrounding $\sim100$~pc region also delay subsequent gas inflows. Stellar feedback therefore regulates both the availability of gas for BH accretion and the onset of the next accretion episode. This is consistent with studies showing that the removal and replenishment of nuclear gas regulate episodic star formation and BH growth \citep{Partmann+2025, Shin+2025, Shin+2026}.

This reduction in the long-term gas supply can nevertheless coexist with short-lived accretion enhancements. As discussed in \citet{Shin+2025}, the high-pressure regions generated by SN explosions can drive nearby low-angular-momentum gas towards the BH, temporarily increasing the accretion rate and jet power. By explicitly accounting for inflow direction and angular momentum, our accretion prescription captures this dynamical response alongside changes in the thermal state of the gas. 

Despite the presence of jet feedback, the CND remains predominantly cold and continues to supply gas to the BH in our simulations. The coexistence of radio jet activity and cold gas fuelling has been observed in a variety of systems, perhaps most notably in NGC~1275, where kpc-scale molecular filaments feed the CND \citep{Oosterloo+2024}. ALMA observations of NGC~1068, a prototypical Seyfert 2 galaxy \citep{Garcia-Burillo+2014}, further reveal complex interactions between the CND gas reservoir and AGN jet, while a systematic study of CNDs in 64 nearby disk galaxies \citep{Garcia-Burillo+2024} indicates that AGN feedback on the CND molecular gas is likely more important in higher luminosity sources, with the radio jet not necessarily leading to a CND gas deficit. Recent molecular gas observations further reveal that radio jets can drive turbulence and disturb the kinematics of the surrounding cold gas without removing the entire gas reservoir \citep{Murthy+2024, Oosterloo+2025}. Although these observations probe systems on substantially larger physical scales than those considered here, they illustrate that mechanical AGN feedback can coexist with the retention and supply of cold nuclear gas.

\subsection{The interplay between stellar and AGN jet feedback in regulating star formation}

While stellar feedback primarily regulates the CND gas reservoir and the overall star formation activity in our simulations, AGN jet feedback modifies the spatial and temporal distribution of star formation through its interactions with the evolving ISM. During the first $\sim5$~Myr after jet launching, shocks propagate through the galactic disc and compress dense clouds, temporarily enhancing star formation. Similar compression-driven enhancement has been reported in simulations of jet--ISM interactions \citep[see e.g.][]{Gaibler+2012, Mukherjee+2018, Bourne+Sijacki2021}.

At later times, SN feedback creates hot, diffuse channels through which the jet preferentially propagates, consistent with recent studies highlighting the importance of ISM structure and turbulence in governing jet propagation and feedback \citep{Borodina+2025, Borodina+2026}. The overpressured jet cocoon expands laterally and drives shocks into the surrounding ISM (see Figure~\ref{fig:e_shock}). On smaller, nuclear scales, the jet also expands through low-density channels created by stellar feedback around the CND, heating the surrounding gas and further reducing the inflow that replenishes the CND (see Figure~\ref{fig:prof} and Appendix~\ref{appendix:ISM_Jet-noJet}). By prolonging the interval required to rebuild the CND gas reservoir, AGN jet feedback may therefore lengthen the time between successive episodes of nuclear star formation \citep{Shin+2023}. This sequence is qualitatively consistent with earlier work showing that cloud compression and turbulent suppression can coexist \citep{Mukherjee+2018, Mandal+2021, Mandal+2024}, and that AGN-driven outflows alter where and when gas fragmentation occurs \citep[see e.g.][]{ZubovasBourne2017}. 

Differences in star formation should, however, be interpreted in the context of the stochastic evolution of the ISM. Once the gas distributions in the two runs diverge, stochastic star formation and differences in the timing of individual SNe can amplify small differences. Notwithstanding this stochasticity, we find that the jet reshapes the spatial distribution of thermodynamic conditions in the ISM, heating and rarefying the gas in some regions while maintaining higher densities and pressures in others.

Within the CND, star formation depends sensitively on the gas mass it retains. In the massive NSC case, efficient cooling renders the total stellar mass formed within the CND largely insensitive to jet feedback. The response may differ in systems with less dynamically important NSCs. More generally, it is worth stressing that the relative importance of stellar and AGN feedback depends on BH growth and the adopted accretion and stellar feedback prescriptions \citep{Koudmani+2021, Koudmani+2022, Wellons+2023, Ortame+2026, Shin+2026}.

\begin{figure*} 
\includegraphics[width=\textwidth]{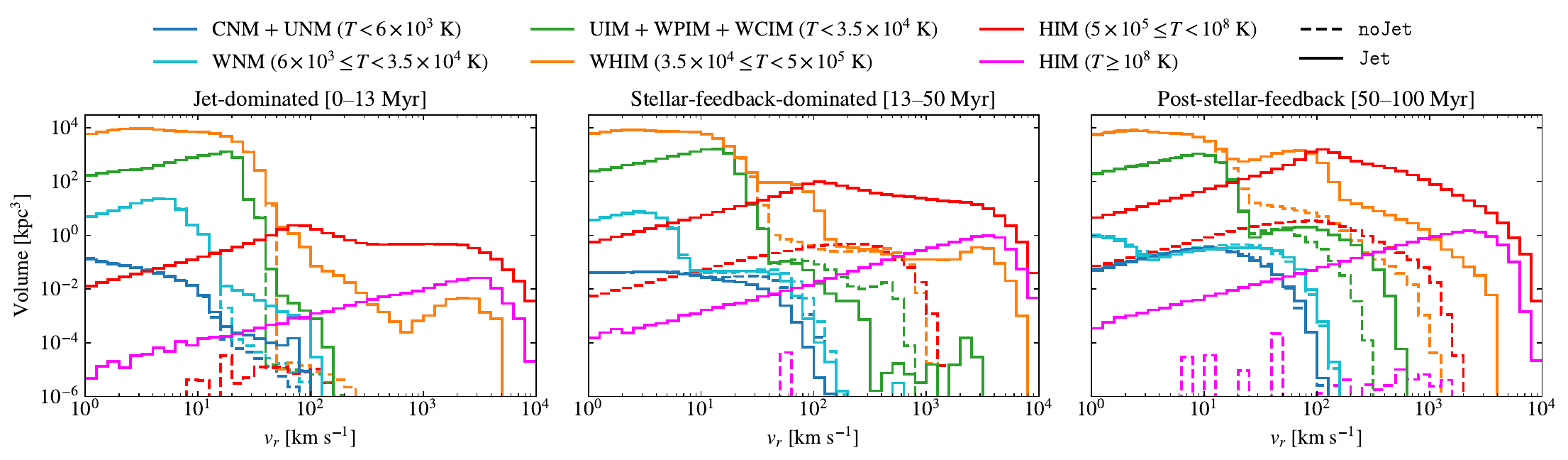}
\caption{Time-averaged distributions of gas volume as a function of outward radial velocity within 40~kpc of the IMBH. From left to right, the panels show the `jet-dominated' ($0-13$~Myr), `stellar-feedback-dominated' ($13-50$~Myr), and `post-stellar feedback' ($50-100$~Myr) stages. Colours distinguish six gas phase groups with temperature ranges given in the legend. Below $3.5\times10^4$~K, gas is classified as neutral or ionised according to the dominant hydrogen ionization state. {\it Solid} and {\it dashed} curves denote simulations with and without an AGN jet, respectively. The jet has little impact on neutral gas but substantially enhances the volume filling factor of fast ionised gas ($\gtrsim10^3$~km~s$^{-1}$). The enhancement extends to the warm ionised gas and persists throughout all three evolutionary stages, with the hottest gas reaching velocities of nearly $10^4$~km~s$^{-1}$. See Section~\ref{sec:v-pdf} for details.}
\label{fig:v-pdf}
\end{figure*}

\subsection{Jet propagation and energy dissipation in the ISM and CGM}

As shown in Figure~\ref{fig:Tslice-large}, the jet follows a complex path through an ISM shaped by fragmentation and SN feedback. Kelvin--Helmholtz instabilities generate turbulence at the jet--ISM interface, while interactions between the jet, its backflows, and SN-driven bubbles reshape the warm gas. The resulting gas structures in turn deflect the jet, consistent with previous studies showing that jet propagation depends on the structure of the multiphase ISM \citep[see e.g.][]{Mukherjee+2018, Talbot+2022, Borodina+2026}.

While the impact of jet feedback on the overall star formation activity is relatively modest in our simulations, the jet has a particularly strong impact on the CGM along the jet propagation direction. This is qualitatively consistent with studies showing that AGN activity in dwarf galaxies can produce hotter and faster outflows despite modest changes in the global SFR \citep{Koudmani+2019}. More quantitatively, our shock analysis in Section~\ref{sec:energy} indicates that the additional heating associated with jet activity is substantially greater in the CGM than within the galactic disc. This CGM heating provides a pathway through which the jet may influence the galaxy over longer timescales. Previous dwarf galaxy simulations suggest that, even when direct suppression of disc star formation is limited, AGN-driven outflows can indirectly regulate the baryon cycle by heating halo gas or disrupting subsequent cosmological inflows \citep{Koudmani+2021, Koudmani+2022, Ortame+2026}. Our simulations capture the initial stage of this process. Determining whether the heated gas escapes, cools and returns, or inhibits further accretion requires applying the same nuclear model we have developed here in a full cosmological environment.

\subsection{Multiphase outflows and their observational signatures}
\label{sec:v-pdf}

Figure~\ref{fig:v-pdf} shows the time-averaged, volume-weighted distributions of outward radial velocity for multiphase gas within 40~kpc of the BH. The three panels correspond to the `jet-dominated' (0--13~Myr), `stellar-feedback-dominated' (13--50~Myr), and `post-stellar-feedback' (50--100~Myr) stages identified from the slice maps in Figure~\ref{fig:slice-cnd}. These distributions show how much volume each gas phase occupies across the range of outflow velocities at each stage. Solid and dashed curves denote the simulation with and without an AGN jet, respectively. Following \citet{Kim+23}, we classify the gas by its temperature and hydrogen ionization state. The phase groups are the cold and unstable neutral media (CNM + UNM), the warm neutral medium (WNM), the unstable ionised, warm photoionised, and warm collisionally ionised media (UIM + WPIM + WCIM), the warm-hot ionised medium (WHIM), and the hot ionised medium (HIM). 

At low outward radial velocities ($\lesssim 60~{\rm km\,s^{-1}}$), the WHIM fills the majority of the outflow volume, while the neutral phases have broadly similar volume distributions regardless of whether a jet is present. Interestingly, during the initial `jet-dominated' phase (0--13~Myr), the volume filling fraction of cold gas ($T < 3.5 \times 10^4$~K) is somewhat enhanced, likely due to the initial jet (and jet-induced shock) propagation through the ISM. Unsurprisingly, the presence of the AGN jet mostly affects the volume fraction occupied by the fast, hot gas with $\gtrsim 10^2-10^3~{\rm km\,s^{-1}}$.

During the `stellar-feedback-dominated' phase (13--50~Myr), the WHIM and HIM in the simulation without an AGN jet also reach outward radial velocities of up to $10^3~{\rm km\,s^{-1}}$, indicating that SN feedback alone can drive fast outflows in this model. However, hot, fast outflows are much more prevalent in the simulation with the AGN jet. In the AGN jet simulation, the time-averaged distribution of the cooler ionised gas (UIM + WPIM + WCIM, green) also extends beyond $10^3~{\rm km\,s^{-1}}$. The largest difference in volume across the high-velocity range occurs in the $5\times10^5 \leq T < 10^8$~K phase, while the hottest component ($T\geq10^8$~K) reaches velocities approaching $10^4~{\rm km\,s^{-1}}$, which remains to be the case in the 'post-stellar feedback' phase (50--100~Myr) as well. 

We note that the evolution of the multiphase gas outflows is likely to be very sensitive to the orientation of the jet with respect to the inner and outer gaseous discs of the galaxy. For our preselected BH spin, and hence jet axis orientation, the interaction of the jet-driven outflow with the ISM in the galactic disc is minimised. We would expect inclined jets, or jets initially propagating directly within the galactic disc, to produce more prominent cold and warm outflow components moving at high velocities \citep{Mukherjee+2018, Talbot+2022, Shende+2026}.

ionised outflows in dwarf galaxies exhibit [\ion{O}{iii}] line widths of several hundred ${\rm km\,s^{-1}}$. The MaNGA dwarf galaxy 8442-1901 has an [\ion{O}{iii}] line width of $W_{80}=396~{\rm km\,s^{-1}}$ \citep{Flores+2025}. Among DESI dwarf galaxies with detected outflows, the median $W_{80}$ is $405~{\rm km\,s^{-1}}$ for AGN hosts and $152~{\rm km\,s^{-1}}$ for non-AGN hosts \citep{morales2026}. The observed $W_{80}$ measures the line-of-sight velocity width containing the central 80 per cent of the line flux. The gas phases in Figure~\ref{fig:v-pdf} under the assumption of collisional ionization equilibrium, the WHIM produces most of the synthetic [\ion{O}{iii}] luminosity, with a smaller contribution from the cooler ionised gas. The outward radial-velocity distributions of both phases extend to several hundred ${\rm km\,s^{-1}}$.

The outward kinetic energy flux carried by ionised gas with temperatures below $5\times10^5~{\rm K}$ (i.e., {\it green} and {\it orange} lines) through a spherical shell at a radius of 2~kpc from the centre is generally significantly higher in the AGN jet simulation, by up to 3-4 orders of magnitude. For example, during the `jet-dominated' phase (0-13~Myr), thanks to efficient AGN-driving, the mass and kinetic energy outflow rates of this gas reach $\sim10^{-3}~\msun\,{\rm yr^{-1}}$ and $\sim2\times10^{37}~{\rm erg\,s^{-1}}$, respectively. Despite having a stellar mass approximately 500 times smaller than that of the dwarf galaxy 8442-1901 ($M_\star\simeq5\times10^9~\msun$), our simulated galaxy exhibits a comparable mass outflow rate and a kinetic energy outflow rate only a factor of $\sim10$ lower than the observational estimates \citep{RodriguezMorales+2025}. Although differences in gas selection and outflow rate estimators complicate a direct comparison, our results highlight the potential of IMBH jets to drive substantial ionised gas outflows on galactic scales, even in very low-mass dwarf galaxies.

\subsection{Radio observability and the fundamental plane of BH activity}
\label{sec:BH-activity}

\begin{figure} 
\includegraphics[width=0.5\textwidth]{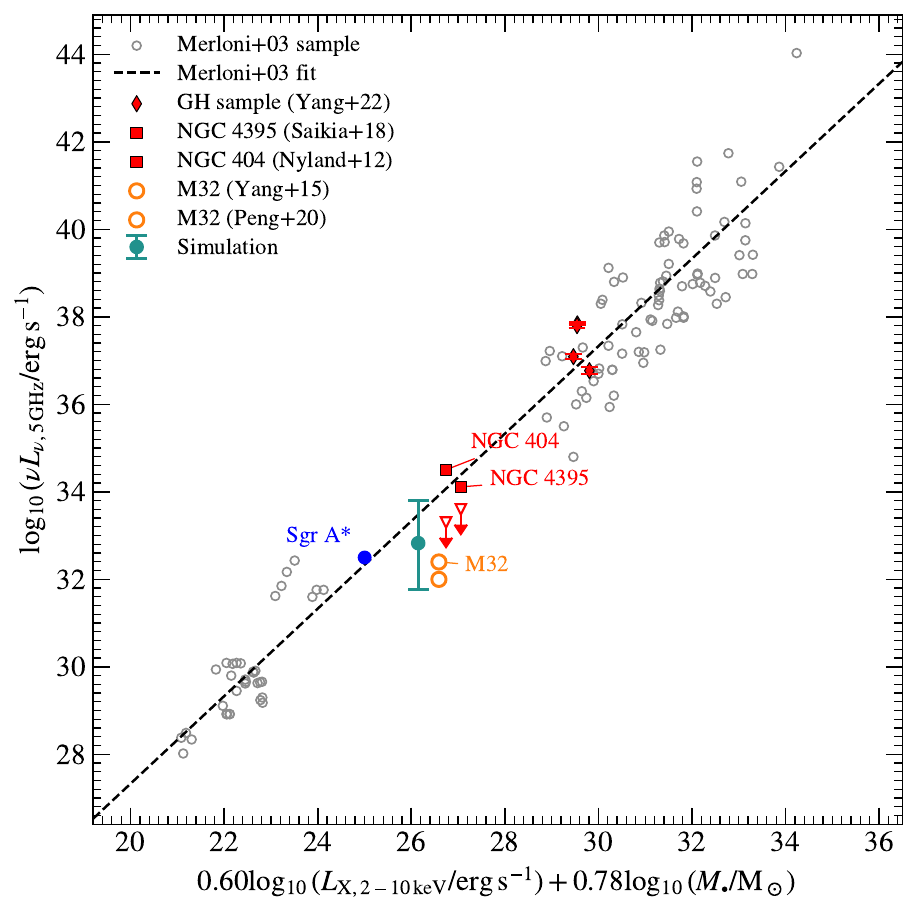}
\caption{Fundamental plane of BH activity. The dashed line shows the fit of \citet{Merloni+2003}. The legend summarises the observational comparison samples and individual radio measurements \citep{Merloni+2003, Nyland+2012, Paragi+2014, Yang+2015, Saikia+2018, Peng+2020, Yang+2022}. {\it Downward arrows} indicate European VLBI Network (EVN) upper limits for NGC~4395 and NGC~404. The {\it teal point} shows the median value from our simulation over 0--100\,Myr. The vertical bar spans the 16th to 84th percentiles of the simulated radio luminosity. We find that our jetted IMBH is consistent with the fundamental plane of BH activity. See Section~\ref{sec:BH-activity} for details.}
\label{fig:fundamental-plane}
\end{figure}

In our simulations, the jet modestly reduces the gas supply to the IMBH. The persistent rotational structure of the CND sustains prograde accretion, but the reduced gas supply leads to slower spin-up than in the run without a jet. By explicitly quantifying the Blandford-Znajek torque (i.e. the loss of BH angular momentum associated with the magnetic extraction of the BH's rotational energy) in post-processing, we find that it accounts for only part of the spin difference between the two runs (see Appendix~\ref{appendix:BH} and Figure~\ref{fig:BH}). Most of the difference arises from reduced accretion-driven spin-up due to the jet-suppressed gas supply. Recent cosmological studies show that BH spin reflects the cumulative effects of gas accretion, BH mergers, and jet-driven spin-down \citep{Beckmann+2025, Husko+2026}. Our simulations illustrate how the structure and supply of nuclear gas regulate the accretion-driven component of this evolution. \citet{Shin+2025} showed that the rotation axis of the CND can change over time in response to gas inflows. Although the BH spin direction can consequently evolve through Bardeen––Petterson alignment, these changes in orientation do not necessarily inhibit spin-up: a rotationally supported CND aligned with the BH spin will continue to supply angular momentum predominantly in the prograde direction, efficiently increasing the dimensionless spin parameter.

The jet injection power is given by Eq.~\ref{eq:e_BZ} and therefore broadly tracks the evolution of the Eddington ratio by construction, as variations in BH mass and spin-dependent jet efficiency remain modest, with the latter ranging from 0.0188 to 0.0207 over the 100 Myr evolution. The injection power rises from approximately $4\times10^{38}\,{\rm erg\,s^{-1}}$ initially, reaching $7\times10^{38}\,{\rm erg\,s^{-1}}$ on several occasions during $t\sim10-40$~Myr (see Appendix~\ref{appendix:BH}). It subsequently declines overall, despite intermittent increases, reaching approximately $3\times10^{38}\,{\rm erg\,s^{-1}}$ at $t=100$~Myr.

To assess the potential observability of this jet activity at radio wavelengths, we calculated the evolution of the synchrotron luminosity at $144$~MHz following \cite{HK+2014} (the see prescription described in Section~\ref{sec:overview}). At each snapshot, we volume-integrate the emissivity of all cells with $f_{\rm jet}\geq10^{-3}$ throughout the computational domain. This yields the intrinsic luminosity before free--free absorption and represents an optimistic estimate under the adopted emission assumptions. The predicted synchrotron luminosity at $144$~MHz generally declines from approximately $10^{19}$ to $10^{18}\, {\rm W\,Hz^{-1}}$ over $100$~Myr. Adopting the LOFAR $144$-MHz sensitivity \citep{Shimwell+2026}, the predicted emission could be detectable at distances of $\sim10$~Mpc during much of the first $50$~Myr, whereas detection at $\sim20$~Mpc would be limited to brief bright episodes. However, these estimates are optimistic, as the detectability of extended radio lobes also depends on their surface brightness and the angular scales recovered by the observations.

Figure~\ref{fig:fundamental-plane} compares the simulated nuclear radio emission with observations of the fundamental plane of BH activity. For each snapshot, we compute the 5\,GHz radio luminosity, $L_{\nu,{\rm 5\,GHz}}$, by integrating the synchrotron emissivity over gas cells within 20\,pc of the BH with a jet-tracer fraction $f_{\rm jet}\geq10^{-3}$. The aperture of 20\,pc is chosen to encompass the jet injection region while restricting the measurement to the immediate vicinity of the BH. We estimated the nuclear 2--10\,keV luminosity as $L_{\rm X}=L_{\rm bol}/15.8$, adopting the median bolometric correction reported by \citet{Ho+2009} for AGN with $L_{\rm bol}/L_{\rm Edd}\lesssim0.1$. We then used the coefficients of \citet{Merloni+2003} to project the X-ray luminosity and BH mass onto the horizontal axis. The teal point marks the median of each plotted coordinate over 0--100\,Myr, and its vertical bar shows the 16th--84th percentile range of the simulated radio luminosity.

Among the nearby galaxies shown in Figure~\ref{fig:fundamental-plane}, NGC~4395 is the closest comparison in terms of NSC and BH masses. Our model starts with a $10^{4}\msun$ BH and a $3.16\times10^{6}\msun$ NSC, comparable to the adopted BH mass of $\sim10^{4}\msun$ and the estimated NSC mass of $\sim2\times10^{6}\msun$ in NGC~4395 \citep{Woo+2019,denBrok+2015}. The host of NGC~4395 has a stellar mass of $\sim8\times10^{8}\msun$ \citep{Woo+2019}, compared with an initial stellar disc mass of $9.8\times10^{6}\msun$ in our model. NGC~404 hosts a more massive BH and NSC, with estimated masses of $5.5\times10^{5}\msun$ and $1.1\times10^{7}\msun$, respectively, and has a stellar bulge mass of $\sim9\times10^{8}\msun$ \citep{Davis+2020,Seth+2010}.

The median simulated radio luminosity lies below the VLA detections of both galaxies and somewhat below the \citet{Merloni+2003} relation at the median projected coordinate, while its 16th--84th percentile range spans that relation. The proximity to the empirical relation is noteworthy because the jet injection power is determined by the Blandford--Znajek prescription and the radio luminosity is calculated from the evolving gas. The fundamental plane is used only for the subsequent comparison. The agreement in luminosity scale is therefore informative even though the observed host galaxies are substantially more massive and the radio measurements probe different physical scales. Furthermore, our findings indicate that the fundamental plane of BH activity is likely to hold for IMBHs, a prediction that future observations combining ngVLA/SKA, Chandra/NewAthena and the ELT may be able to test.

\subsection{Caveats and future directions}

Our simulations consider a single isolated dwarf galaxy with a specific set of BH and NSC properties. The mass and density profile of the NSC influence the accumulation and retention of gas within the CND, and hence the relative importance of stellar and AGN jet feedback may depend on the nuclear environment. We also initialise the BH spin perpendicular to the galactic disc. A jet initially inclined to the disc may interact differently with dense gas, altering the distribution of energy between the ISM and CGM.

We adopt a geometrically thin accretion disc model, although geometrically thick, radiatively inefficient accretion flows may develop at the low Eddington ratios found in our simulations. The accretion disc geometry affects both the alignment between the BH and the accretion disc and the magnetic flux threading the BH horizon, potentially altering the evolution of jet power and direction \citep{Koudmani+2024, Husko+2026}. We also assume a fixed jet mass-loading factor and neglect accretion disc winds and AGN radiative feedback, which may couple to the CND and surrounding ISM differently from collimated jets. Careful exploration of these different AGN feedback channels, which may also operate simultaneously, is an important avenue to explore in future work.

Although our refinement scheme ensures high spatial resolution in the nuclear region and in gas containing jet material, the surrounding CGM is resolved at comparatively lower spatial resolution. Energy transport through sound waves and internal gravity waves, as investigated in galaxy-cluster simulations \citep{Bourne+Yang2023review, Reynolds+2015, Bambic+Reynolds2019}, may therefore not be adequately captured in our simulations. The importance of these mechanisms also depends on the stratification of the ambient medium and the dynamical evolution of the lobes. Simulations with increased spatial resolution in the ambient CGM and longer integration times would help establish their contribution to the redistribution of jet energy in dwarf galaxies.

Our simulations neglect magnetic fields and cosmic rays (CRs). In the shear layers where the galactic disc interacts with the jet, cocoon, or backflows, magnetic tension could suppress Kelvin--Helmholtz instabilities and reduce mixing between cold and hot gas, as suggested by magnetised jet and radiative mixing-layer simulations \citep{Mukherjee+2020, Das+Gronke2024}. On larger scales, magnetic draping around lobes expanding or rising through the CGM could inhibit some Kelvin--Helmholtz and Rayleigh--Taylor modes and prolong lobe survival, analogous to the behaviour found in magnetised cluster-jet simulations \citep[][Bourne et al., in prep]{Ehlert+2018}. The magnitude of these effects depends on magnetic-field strength and geometry, turbulent driving, and cooling efficiency: magnetic fields do not universally suppress mixing or cold-gas growth \citep{Das+Gronke2024, HidalgoPineda+2024}.

If a fraction of the injected jet energy is carried by CRs or transferred to them at shocks, the partition between thermal and non-thermal pressure within the lobes and the spatial distribution of energy deposited in the CGM may change \citep{Ruszkowski+2017, Bourne+Yang2023review, Su+2026}. Simulations of more massive galaxies have shown that CR-dominated jets can suppress cooling flows more efficiently than kinetic or thermal jets at comparable energy injection rates, owing to the non-thermal pressure support provided by CRs \citep{Sijacki+2008, Su+2021, Su+2024}. Whether this mechanism is similarly effective in the shallower gravitational potentials of dwarf galaxies remains to be investigated. CRs can also provide pressure support in regions where thermal energy is rapidly lost through radiative cooling, potentially modifying gas inflows and outflows around the CND. Simulations of dwarf galaxies have demonstrated that SN-generated CRs can substantially alter star formation and outflow properties \citep{Chen+2016, Dashyan+Dubois2020, Martin-Alvarez+2023, Martin-Alvarez+2026}, with the magnitude of these effects depending on the adopted CR transport prescription \citep{Dashyan+Dubois2020}. Recent cosmological simulations further highlight the sensitivity of star formation and galactic outflows in low-mass haloes to the adopted CR transport model \citep{Bieri+2026}, as well as the importance of CRs in shaping the interplay between stellar and AGN feedback in dwarf galaxies \citep{Koudmani+2025}. Accounting for CR injection and transport from both AGN jets and SNe may therefore alter the relative contributions of stellar and AGN feedback to gas circulation and the thermal evolution of the ISM and CGM.

\section{Conclusions}
\label{sec:conclusion}

We have performed high-resolution hydrodynamical simulations of an isolated dwarf galaxy hosting an intermediate-mass black hole (IMBH) and a nuclear star cluster (NSC), combining a `star-by-star' model, which resolves multiphase ISM and nuclear gas inflows, with a subgrid accretion disc model and Blandford--Znajek jet feedback. Our simulations follow the formation and evolution of a circumnuclear disc (CND) and resolve gas inflows down to the self-gravity radius of the accretion disc, reaching spatial resolutions of $\lesssim0.01$~pc in the nuclear region. The mass and angular momentum supplied by the resolved gas govern the coupled evolution of the accretion disc and BH, and hence the power and direction of the jet, which are computed self-consistently using prescriptions calibrated on GRMHD simulations. By comparing simulations with and without an AGN jet over $100$~Myr, we investigate the interplay between stellar and AGN jet feedback across spatial scales from the accretion disc to the CGM. Our main conclusions are as follows.

$\bullet$ \textbf{CND evolution and BH fuelling:} The NSC promotes the formation of a cold, dense CND with a characteristic radius of $\sim10$~pc. Despite sustained heating by the jet, the CND remains predominantly cold and continues to supply gas to the BH. Its long-term evolution is governed primarily by in-situ star formation and stellar feedback. Stellar feedback also heats and rarefies the surrounding ISM, while additional heating by the jet reduces subsequent gas inflows and delays the replenishment of the CND. Overall, AGN jet feedback has a moderate effect on BH mass growth, reducing the BH accretion rate by approximately $0.5$~dex for much of the evolution. Our findings support a picture in which multiphase gas spanning a wide range of thermodynamic states can coexist within the nuclear regions of dwarf galaxies, sustaining both the fuelling of and feedback from IMBHs.\\

$\bullet$ \textbf{Jet--ISM coupling:} The jet rapidly breaks out of the galactic disc and inflates an overpressured bipolar cocoon. Lateral shocks heat and compress the ISM across tens to hundreds of parsecs, while circulation within the lobes drives backflows towards the galactic plane. Interactions between these backflows, SN-driven outflows, and the clumpy ISM produce an increasingly asymmetric and complex multiphase structure. Cold, dense gas obstructs or deflects the jet, whereas low-density channels opened by stellar feedback facilitate its propagation. The morphology and energy transport of the jet are therefore regulated by the evolving ISM that stellar and AGN jet feedback jointly shape. Current and upcoming high-spectral-resolution observations of the ionised and neutral gas, such as WEAVE-LIFU, MeerKAT/SKA, and HARMONI on ELT, will enable direct tests of our predictions for jet- and SN-driven turbulence in the multiphase ISM of dwarf galaxies. \\

$\bullet$ \textbf{Nuclear and galactic star formation:} Jet feedback modifies both the spatial distribution and temporal evolution of star formation through competing processes of compression and heating. Early lateral shocks and subsequent jet-driven backflows compress dense gas and temporarily enhance star formation, whereas shock heating near the BH and beyond the CND boundary suppresses star formation and gas inflow. Despite these differences, the total stellar mass formed within the CND is not significantly affected. Stellar feedback primarily governs the long-term decline of nuclear star formation, while AGN jet feedback helps maintain the hot gas surrounding the CND, potentially prolonging the interval between successive episodes of nuclear star formation.\\

$\bullet$ \textbf{Feedback energetics and shock heating:} Within the central kiloparsec, the cumulative energy supplied by the jet is comparable to that injected by SNe, while the estimated energy required to maintain photoionised gas is significantly larger. These feedback channels, however, couple to the surrounding gas through different mechanisms and on different spatial scales. Our shock analysis reveals that the additional irreversible dissipation and compressive heating associated with jet activity, which constitute a large fraction of the injected jet energy, are substantially greater on CGM scales than within the galactic disc. To further constrain the `preventative' versus `localised' nature of AGN jet feedback, a much-needed next step is detailed numerical studies at a spatial resolution comparable to that of our simulations, exploring a range of jet inclinations set self-consistently by cosmological gas accretion. \\

$\bullet$ \textbf{Multiphase outflows:} The principal difference between the galactic outflows in the two simulations lies in the outward radial velocity distribution of gas with $T \gtrsim 3 \times 10^4$~K. In the presence of the AGN jet, both the warm-hot ionised medium and the hot ionised medium reach characteristic velocities of $10^3$--$10^4~{\rm km\,s^{-1}}$, while stellar feedback alone drives hot gas to typical velocities of a few hundred ${\rm km\,s^{-1}}$. The outflow velocities of the warm neutral and warm ionised media are also enhanced by the jet activity, and are comparable in magnitude to the ionised-gas line widths observed with MaNGA and DESI in dwarf galaxies. We note that the multiphase outflow velocities are likely to be even higher for inclined jets.\\

$\bullet$ \textbf{Radio observability:} Under our simplified assumptions for the synchrotron emission, we find that the AGN jet radio emission at 144~MHz could be detectable with LOFAR out to distances of $\sim 10$~Mpc, subject to surface-brightness sensitivity limitations. The predicted nuclear 5~GHz radio luminosities also place our simulated system broadly on the empirical fundamental plane of BH activity. This agreement is noteworthy, given that the jet power is derived from the Blandford--Znajek process calibrated on GRMHD simulations, rather than tuned to reproduce observed radio properties. Our results therefore predict that jetted dwarf galaxies should lie on the fundamental plane of BH activity, a prediction that future observations combining ngVLA/SKA, Chandra/NewAthena and the ELT may be able to test.

Overall, our simulations demonstrate that the impact of AGN jet feedback in dwarf galaxies emerges from a coupled, multi-scale feedback cycle. The nuclear gas reservoir and stellar feedback regulate BH accretion and hence jet activity, while the jet modifies the thermodynamic and kinematic structure of the surrounding gas and its subsequent supply to the nucleus. Although stellar feedback primarily regulates the long-term star formation history in our simulated galaxy, AGN jet feedback also alters BH growth as well as gas circulation in the nuclear region, and the thermal and kinematic properties of the CGM. Extending this framework to cosmological environments will be important for determining how these processes influence the long-term baryon cycle and the growth of IMBHs in low-mass galaxies.

\section*{Acknowledgements}
We would like to thank Victoria Bollo, Martin Hardcastle and Raffaella Morganti for useful discussions and helpful comments during the development of this manuscript. E.S. and D.S. acknowledge support from the Science and Technology Facilities Council (STFC) under grant ST/W000997/1. M.A.B. is supported by a UKRI Stephen Hawking Fellowship (EP/X04257X/1). S.K. acknowledges support from the Royal Society under grant number URF\textbackslash R1\textbackslash 251867. This work was enabled by the University of Cambridge Research Computing Service (www.csd3.cam.ac.uk), funded by Dell EMC and Intel using Tier2 funding from the Engineering and Physical Sciences Research Council (capital grant EP/P020259/1), together with DiRAC funding from the STFC (www.dirac.ac.uk). We also made use of the DiRAC@Durham facility managed by the Institute for Computational Cosmology on behalf of the STFC DiRAC HPC Facility. The equipment was funded by BEIS capital funding via STFC capital grants ST/P002293/1, ST/R002371/1 and ST/S002502/1, Durham University, and STFC operations grant ST/R000832/1. DiRAC forms part of the National e-Infrastructure. ChatGPT (OpenAI) was used to assist with language editing, improving the clarity of the manuscript. All AI-assisted suggestions were critically reviewed by the authors.

\section*{Data Availability}

The data underlying this article will be shared on reasonable request to the corresponding author.



\bibliographystyle{mnras}
\bibliography{ref} 




\appendix

\section{Dependence of jet efficiency on accretion-disc thickness}
\label{appendix:BZ-eff}

 \begin{figure*}
\includegraphics[width=\textwidth]{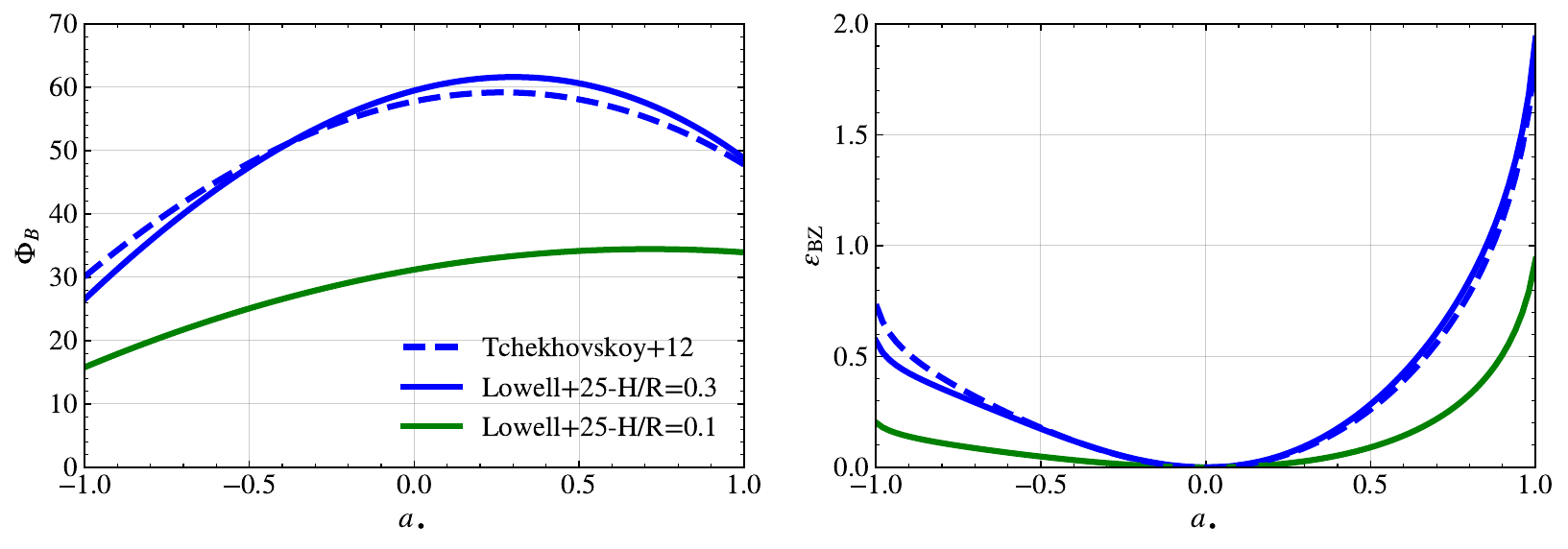}
    \caption{Dimensionless magnetic flux $\Phi_{\rm B}$ (left) and Blandford--Znajek efficiency $\epsilon_{\rm BZ}$ (right) as functions of BH spin parameter, $a_\bullet$, comparing calibrations based on GRMHD simulations by \citet{Lowell+2025} for $H/R=0.3$ and $0.1$ and by \citet{Tchekhovskoy+2012}. See Appendix~\ref{appendix:BZ-eff} for details.}
    \label{fig:eBZ}
\end{figure*}

The power of jets launched through the Blandford--Znajek mechanism depends on the BH spin and the magnetic flux threading the event horizon. Historically, geometrically thin accretion discs were expected to be inefficient at sustaining powerful jets because their relatively slow radial inflow allows magnetic flux to diffuse outwards rather than being advected inwards. However, recent GRMHD simulations have demonstrated that even thin discs can launch powerful jets if sufficient magnetic flux is retained. In particular, in the magnetically arrested disc (MAD) state, the accumulated magnetic field influences the structure and angular momentum transport of the inner accretion flow, while the saturation level of magnetic flux and the resulting jet power can depend on the geometrical thickness of the disc \citep{Liska+2022,Lowell+2025}. To examine this dependence, Figure~\ref{fig:eBZ} compares the dimensionless magnetic flux $\Phi_{\rm B}$ obtained from our fits to the GRMHD simulation results of \citet{Lowell+2025} for $H/R=0.3$ and $0.1$ and \citet{Tchekhovskoy+2012}, along with the corresponding jet efficiencies $\epsilon_{\rm BZ}$ calculated from these fits.

In the left-hand panel, our fit to the $H/R=0.3$ results of \citet{Lowell+2025} broadly agrees with that of \citet{Tchekhovskoy+2012}, as both studies consider geometrically thick, radiatively inefficient MAD accretion flows and share some underlying GRMHD simulations. In contrast, the $H/R=0.1$ fit yields systematically lower magnetic flux across the entire spin range.

The right-hand panel shows that the jet efficiency vanishes for a non-spinning BH ($a_\bullet=0$) and increases rapidly with the magnitude of the BH spin, reflecting the more efficient extraction of rotational energy from rapidly spinning BHs. However, the jet efficiency is substantially lower for $H/R=0.1$. 
At high prograde spins, the jet efficiency can exceed unity. Here, the jet efficiency is defined as the ratio of the jet power to the rest-mass energy accretion rate. An efficiency greater than unity therefore indicates that the jet power exceeds the rest-mass energy accretion rate. This does not violate energy conservation, as the Blandford--Znajek mechanism extracts rotational energy stored in the BH to power the jet.

The dependence of the jet efficiency on disc thickness also affects the BH spin evolution. In thinner MAD discs, the electromagnetic spin-down torque is weaker than in thicker MAD discs, resulting in a higher equilibrium spin. \citet{Lowell+2025} find an equilibrium spin of $a_{\bullet,\rm eq}\simeq0.29$ for $H/R=0.1$, compared to $a_{\bullet,\rm eq}\simeq0.07$ for $H/R=0.3$. In this work, we adopt the $H/R=0.1$ calibration and set the initial BH spin to $a_{\bullet,0}=0.25$, slightly below the equilibrium value predicted by \citet{Lowell+2025}.

\section{BH accretion and spin evolution}
\label{appendix:BH}
 \begin{figure*} \includegraphics[width=\textwidth]{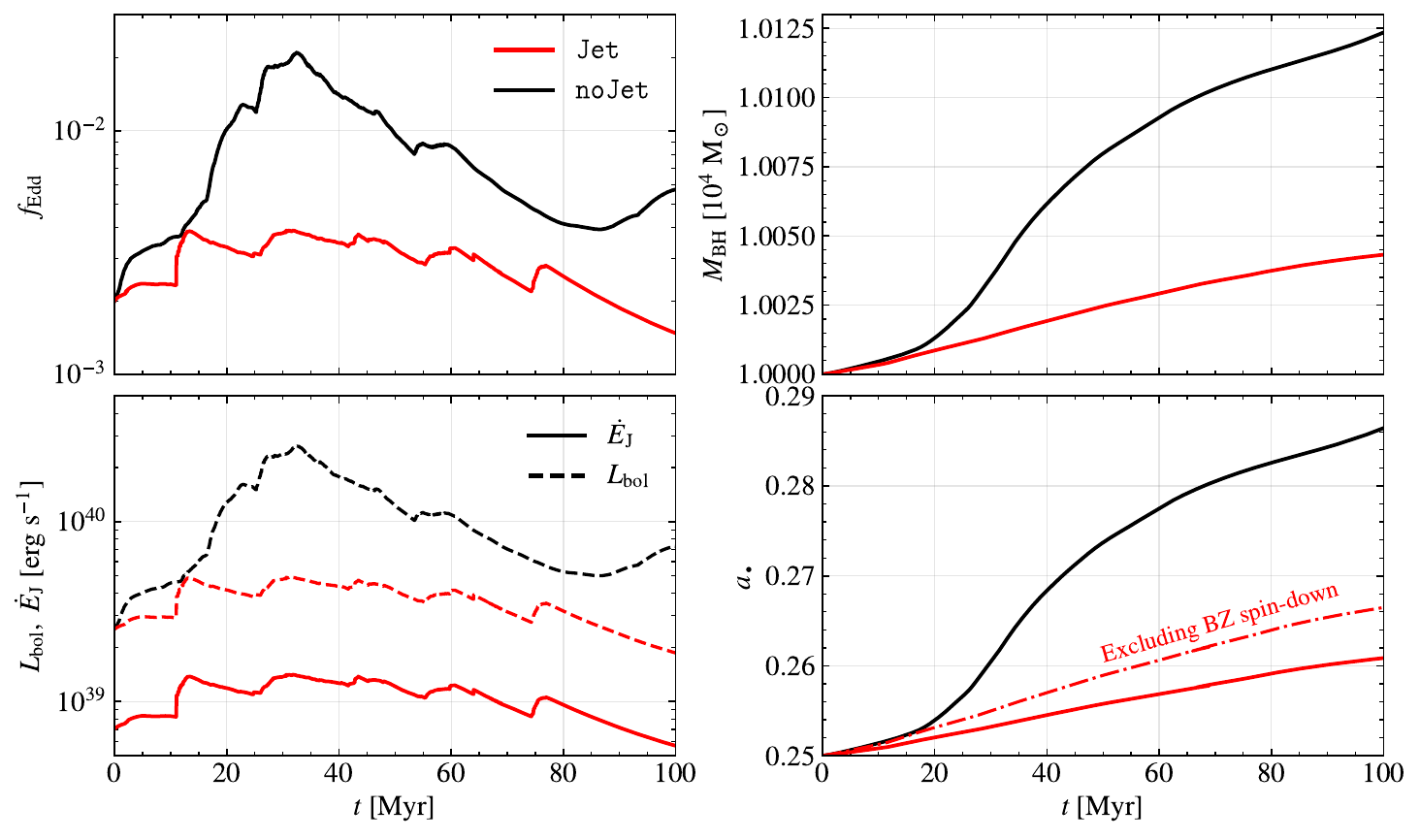}
 \caption{Time evolution of the BH Eddington ratio $f_{\rm Edd}$ ({\it upper left}), mass $M_{\rm BH}$ ({\it upper right}), bolometric luminosity $L_{\rm bol}$ and jet power $\dot{E}_{\rm J}$ ({\it lower left}), and dimensionless spin parameter $a_\bullet$ ({\it lower right}). {\it Red} and {\it black} denote the simulations with and without the AGN jet, respectively. In the {\it lower left} panel, {\it dashed} curves show $L_{\rm bol}$, and the {\it solid red} curve shows $\dot{E}_{\rm J}$ in the simulation with the AGN jet. In the {\it lower right} panel, the {\it red dash-dotted} curve shows the spin evolution recalculated in post-processing with the Blandford–Znajek torque omitted, using the mass and angular momentum inflow histories from the AGN jet run. The difference between the two {\it red} curves shows how much the Blandford–Znajek torque reduces the net spin-up for the same inflow history. See Appendix~\ref{appendix:BH} for details.}
\label{fig:BH}
\end{figure*}
Figure~\ref{fig:BH} shows the impact of jet feedback on the BH accretion rate, mass growth, energy output, and spin evolution. It is important to note that the simulation without the AGN jet retains the reduction in the BH accretion rate due to jet mass loading, but does not inject the corresponding mass, energy, or momentum into the surrounding gas.

In the simulation without the AGN jet, the CND continuously supplies cold and dense gas to the BH, causing $f_{\rm Edd}$ to increase and reach a maximum of $\sim2\times10^{-2}$ at $t\sim30$~Myr. Although a CND is also present in the simulation with the AGN jet, the jet repeatedly heats and displaces gas near the BH, including direct heating of gas around the self-gravity radius ($r_{\rm SG}$), thereby suppressing the gas supply to the accretion disc and keeping $f_{\rm Edd}$ mostly within a few times $10^{-3}$. 

The two runs exhibit broadly similar $f_{\rm Edd}$ before SN feedback begins to influence the gas evolution. During the `stellar-feedback-dominated' phase ($13-50$~Myr), the accretion rate in the simulation without the AGN jet increases substantially despite the continuing decline in the CND mass, whereas the increase is much less pronounced in the simulation with the AGN jet. SN-driven outflows push low-angular-momentum gas near the BH inwards, increasing the accretion disc mass and sustaining a high accretion rate. The intermittent boosts seen in both simulations coincide with these SN events. This positive effect of SN-driven flows on the BH accretion rate would be difficult to capture using Bondi accretion, which is highly sensitive to the gas sound speed. During the `post-stellar-feedback' phase ($50-100$~Myr), the CND remains present, but the gas supply to the accretion disc becomes insufficient, leading to a gradual decline in the BH accretion rate.

The lower-left panel shows the time evolution of the bolometric luminosity, $L_{\rm bol}$, and the jet power, $\dot{E}_{\rm J}$. Both quantities closely follow the evolution of the BH accretion rate. In the simulation without the AGN jet, $L_{\rm bol}$ reaches a peak of a few times $10^{40}$~erg~s$^{-1}$ at $t\sim30$~Myr, whereas in the simulation with the AGN jet, it remains at $3-4 \times 10^{39}$~erg~s$^{-1}$ throughout most of the evolution. The jet power is typically of order $10^{39}$~erg~s$^{-1}$. Despite its relatively modest power, the jet effectively regulates the gas distribution near the BH and the gas supply to the accretion disc, thereby suppressing BH accretion.

Owing to the rotationally supported structure of the CND, BH accretion consistently spins up the BH. In the simulation with the AGN jet, this accretion-driven spin-up is lower due to the AGN feedback, while the Blandford--Znajek torque provides an additional spin-down effect \citep[see Eq.~36 in][]{Talbot+2021}. Consequently, the spin increases from $a_\bullet=0.25$ to approximately $0.287$ in the simulation without the AGN jet, whereas the final spin remains at approximately $0.261$ in the simulation with the AGN jet. A post-processing calculation in which only the Blandford--Znajek torque is removed from the accretion history of the simulation with the AGN jet yields the final spin of $a_\bullet\simeq0.267$. This indicates that approximately $77\%$ of the difference in the final spin between the two runs is associated with their different accretion histories, while the remaining $\sim23\%$ is attributable to the direct spin-down effect of the Blandford--Znajek torque. 

The evolution of the BH spin direction is closely linked to the angular momentum of the CND. Initially, the BH spin and the accretion disc are both aligned with the galactic disc. While the orientation of the accretion disc responds sensitively to changes in the angular momentum direction of the CND, the BH spin gradually aligns with the accretion disc through the Bardeen--Petterson torque on timescales ranging from a few to several tens of Myr. In \citepalias{Shin+2025}, gas inflows and outflows continually reoriented the CND, causing its misalignment angle relative to the galactic disc to fluctuate within $\sim45^\circ$. In the present simulations, the BH spin remains within $\sim4^\circ$° of the angular momentum direction of the galactic disc throughout the evolution, irrespective of the presence of the AGN jet. The orientation of the CND also shows no significant difference between the two runs.

\section{ISM evolution: the effect of AGN jet feedback}
\label{appendix:ISM_Jet-noJet}

\begin{figure} \includegraphics[width=0.5\textwidth]{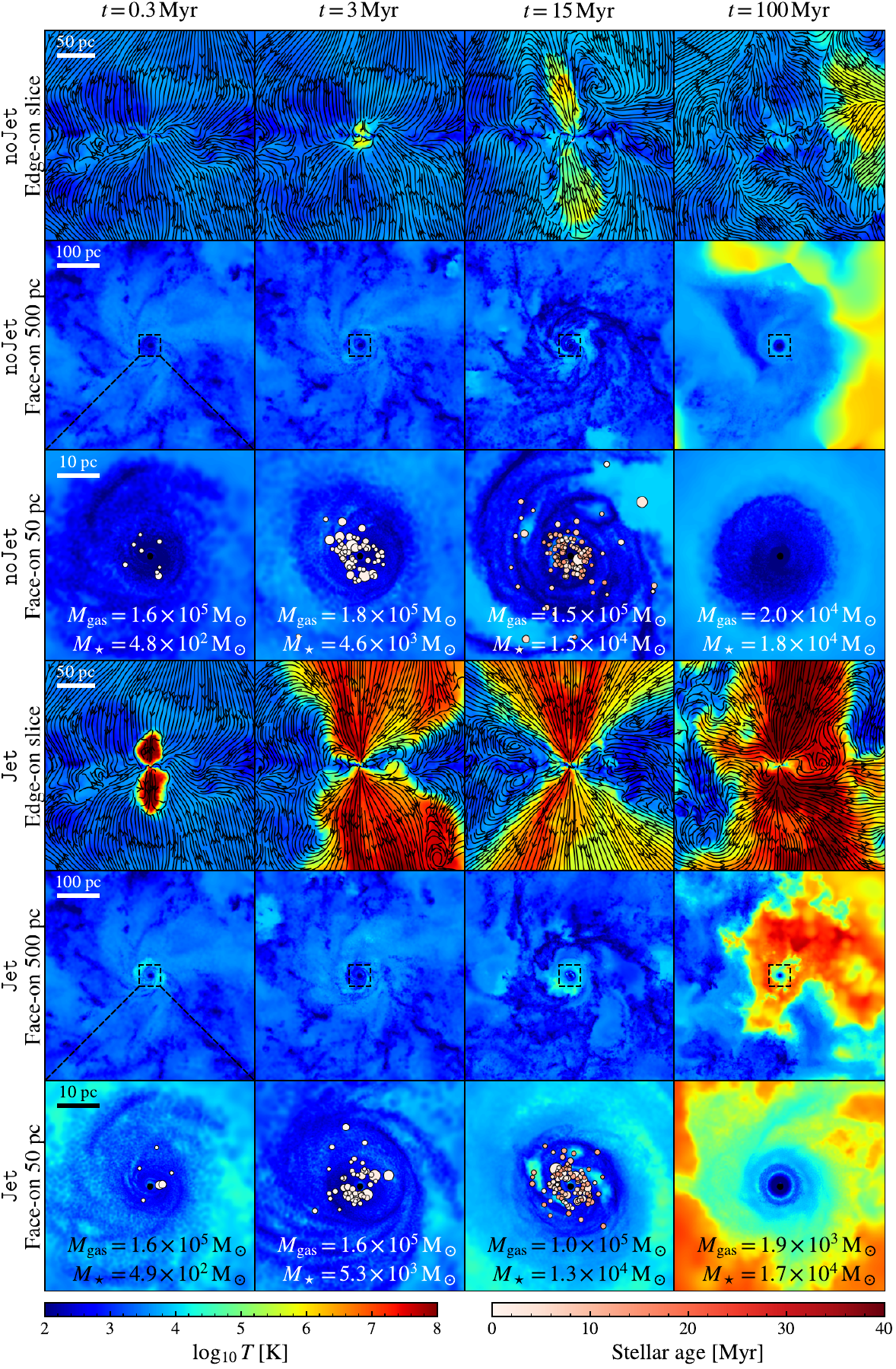}
 \caption{Gas temperature in the simulation without the AGN jet ({\it top three} rows) and the simulation with the AGN jet ({\it top three} rows) at 0.3, 3, 15, and 100~Myr, from {\it left} to  {\it right}. For each simulation, the rows show an edge-on temperature slice with in-plane gas velocity streamlines, a face-on temperature projection spanning 500~pc, and a face-on projection of the central 50~pc. {\it Dashed squares} mark the regions shown in the zoomed panels below. {\it Circles} in the zoomed panels represent individual massive stars, with marker size proportional to stellar mass and colour indicating stellar age. The gas and stellar masses within each zoomed region are annotated in the corresponding panel. See Appendix ~\ref{appendix:ISM_Jet-noJet} for details.}
\label{fig:Jet-vs-noJet}
\end{figure}

Figure~\ref{fig:Jet-vs-noJet} compares the time evolution of the gas and stellar distributions in the simulations without and with the AGN jet at four epochs: $t = 0.3, 3, 15$, and 100~Myr, with each run shown as a 500~pc view of the full region together with a 50~pc zoom of the central region. All panels are computed over a line-of-sight depth of 50~pc.

At $t=0.3$ Myr, the edge-on slice of the AGN jet run shows two compact, hot lobes on opposite sides of the BH. By $t=3$ Myr, the lobes extend along the jet axis to the upper and lower edges of the panel, and the hot region around the axis has widened. Over the same interval, heating in the simulation without the AGN jet remains confined to the central region.
Despite the growth of the hot lobes between $t=3$ and 15~Myr, the face-on zooms show that a cold CND persists around the BH. By $t=15$ Myr, the gas mass in the 50 pc zoom is $1.0\times10^5\msun$ in the simulation with the AGN jet and $1.5\times10^5\msun$ in the other run. This difference reflects the greater gas loss driven by stellar feedback in the simulation with the AGN jet during the early stages of jet evolution.

By $t=100$ Myr, cold gas remains in the immediate vicinity of the BH in the simulation with the AGN jet, surrounded by an extended region of hot gas. In the simulation without the AGN jet, gas has begun to flow back into the CND. The difference in CND gas mass has grown to roughly a factor of ten, with $1.9\times10^3\msun$ in the simulation with the AGN jet and $2.0\times10^4\msun$ in the other run. SN feedback contributes to the hot gas around the CND in both runs. In the simulation with the AGN jet, the jet can expand into the low-density cavities excavated by SNe, helping sustain the hot phase around the CND. The persistence of this hot gas can impede renewed inflow, delaying the replenishment of the CND and the onset of the next episode of star formation.

\bsp	
\label{lastpage}
\end{document}